\documentclass[pdflatex,sn-basic]{sn-jnl}

\usepackage{graphicx}%
\usepackage{multirow}%
\usepackage{mathrsfs}%
\usepackage{amsmath,amssymb,amsfonts}%
\usepackage{amsthm}%
\usepackage[title]{appendix}%
\usepackage{xcolor}%
\usepackage{textcomp}%
\usepackage{manyfoot}%
\usepackage{booktabs}%
\usepackage{algorithm}%
\usepackage{algorithmicx}%
\usepackage{algpseudocode}%
\usepackage{listings}%
\usepackage{subfig}
\usepackage{orcidlink}
\usepackage{makecell}
\usepackage{natbib}
\providecommand{\burl}[1]{\url{#1}}

\graphicspath{
    {img/cantilever_beam_example/}
    {img/classical_connections_2d/}
    {img/cantilever_beam_example/}
    {draw/}
    {draw/alcoa_bracket/}
    {draw/lattice_conn/}
    {draw/cell_conn_3d/}
    {draw/mapping/}
    {draw/lbracket/}
    {draw/mbb/}
    {draw/cantilever/}
}

\theoremstyle{thmstyleone}%
\theoremstyle{thmstyletwo}%
\newtheorem{remark}{Remark}%

\theoremstyle{thmstylethree}%
\newtheorem{definition}{Definition}%

\newcommand{\thosefieldsaway}[1]{}
\let\oldurl\url
\providecommand{\doi}[1]{\oldurl{https://doi.org/#1}}
\renewcommand{\url}[1]{} 
\newcommand{\eprint}[2][]{}

\begin{document}
	\title[A density-bridged level-set framework for smooth-boundary topology optimization]{A density-bridged level-set framework for smooth-boundary topology optimization}
	
	\author[1]{\fnm{Yinwu}\sur{Xue} \href{https://orcid.org/0009-0008-2937-2509}{\includegraphics[height=2.0ex]{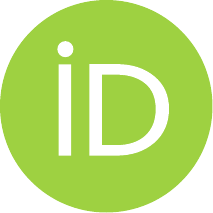}}}
    \email{friedparrot@mail.nwpu.edu.cn}
	
	\author*[1]{\fnm{Weizhu} \sur{Yang}
        \href{https://orcid.org/0000-0002-8971-3132}{\includegraphics[height=2.0ex]{Orcidlogo.pdf}}
    }\email{wzhyang@nwpu.edu.cn}
	
	\author[2]{\fnm{Zhenan} \sur{Zhao} \href{https://orcid.org/0000-0002-7288-6424}{\includegraphics[height=2.0ex]{Orcidlogo.pdf}}
    }\email{fyzzn@buaa.edu.cn}
	
	\author*[3]{\fnm{Shikun} \sur{Chen}
        \href{https://orcid.org/0000-0001-5958-7545}{\includegraphics[height=2.0ex]{Orcidlogo.pdf}}
    }\email{chenshikun@nbufe.edu.cn}
    
    \affil*[1]{\orgdiv{School of Mechanics and Transport Engineering}, \orgname{Northwestern Polytechnical University}, \orgaddress{\city{Xi'an}, \postcode{710129}, \state{Shaanxi}, \country{PR China}}}
    
    \affil[2]{\orgdiv{Hangzhou International Innovation Institute}, \orgname{Beihang University}, \orgaddress{\postcode{311115}, \state{Zhejiang}, \country{PR China}}}
        
    \affil*[3]{\orgdiv{College of Finance and Information}, \orgname{Ningbo University of Finance \&  Economics}, \orgaddress{\street{XueYuan Road 899}, \city{Ningbo}, \postcode{315175}, \state{Zhejiang}, \country{PR China}}}
    
	
	
	\abstract{
        We propose the density-bridged level-set method (DB-LSM), an efficient topology optimization framework that couples the density and level-set fields through a dynamic, differentiable mapping with embedded volume constraints. DB-LSM leverages the fast convergence and computational efficiency of density-based methods while preserving the smooth boundary characteristics of the level-set method, producing additive-manufacturing-friendly topologies. Based on the differentiable mapping and sensitivity transfer mechanism, we establish a density-bridged updating scheme. The DB-LSM framework also allows switching seamlessly between density-bridged global exploration and level-set-based boundary refinement. By combining different updating schemes with an adaptive staging scheduler, DB-LSM can produce smooth geometries within a range of maximum iteration budgets without requiring strict convergence. Finally, we demonstrate the advantages of this framework through several numerical examples, including a heterogeneous lattice connection that illustrates a potential application case. The code implementation of the DB-LSM framework is open-sourced at \href{https://github.com/FRIEDparrot/DB-LSM}{https://github.com/FRIEDparrot/DB-LSM}.
    }
	
	\maketitle 
	\section{Introduction} \label{sec:introduction} 
    
    Topology optimization (TO) is a general and versatile approach that searches for optimal structures. It has undergone significant development over the past several decades. The earliest variant is the homogenization method~\citep{bendsoeGeneratingOptimalTopologies1988a,  allaireShapeOptimizationHomogenization1997}. After that, density-based methods such as solid isotropic material with penalization (SIMP), proposed by~\citet{bendsoeOptimalShapeDesign1989}, have dominated the field thanks to their high computational efficiency and adaptability. 
    
    However, as a density-based approach, SIMP suffers from non-physical material transition regions near boundaries, checkerboarding, and  staircase pixels~\citep{schmidtLevelsetTopologyOptimization2024,  vandijkExplicitLevelsetbasedTopology2012, bendsoeTopologyOptimizationTheory2004}. Such gray regions and poor boundaries lead to degraded geometric continuity, stress concentrations, and heavy post-processing~\citep{jezekSmoothGeometryExtraction2025}. These limitations become especially crucial in emerging fields, such as additive manufacturing (AM), design of complex lattice structures and functional metamaterials~\citep{sandersOptimalContinuousMultilattice2021, ferroNewFluidbasedStrategy2022a, yanHybridLevelSet2024, tangBidirectionalEvolutionaryStructural2015}, and generation of structural design datasets. All of these impose stringent requirements on clean, high-fidelity  structures and smooth boundaries~\citep{cangOneshotGenerationNearoptimal2019,  kollmannDeepLearningTopology2020a}. 
    
    
    
    To improve the boundary quality, explicit-boundary approaches such as the level-set method (LSM)~\citep{osherFrontsPropagatingCurvaturedependent1988, sethianStructuralBoundaryDesign2000, wangLevelSetMethod2003, allaireStructuralOptimizationUsing2004,  yulinLevelSetMethod2004a, yulinLevelSetMethod2004} were applied in many optimization cases. These approaches preserve clean boundaries throughout iterations and handle topological changes and component merging naturally~\citep{burgerFrameworkConstructionLevel2003}. However, classical LSM suffers from limited capability of hole nucleation, high sensitivity to initial conditions, and significant computational overhead~\citep{allaireStructuralOptimizationUsing2005, allaireChapter1Shape2021}. To mitigate these drawbacks, topological derivatives were integrated into LSM to allow for spontaneous hole generation~\citep{novotnyTopologicalSensitivityAnalysis2003, sokolowskiTopologicalDerivativeShape2006, burgerIncorporatingTopologicalDerivatives2004, allaireChapter1Shape2021, allaireStructuralOptimizationUsing2005, vandijkLevelsetMethodsStructural2013}.  Modern LSM variants, including reaction-diffusion evolution-based LSM~\citep{liuStructureTopologyOptimization2005, otomoriMatlabCodeLevel2015}  and  radial-basis-function (RBF)-based parametric LSM~\citep{wangRadialBasisFunctions2005, wangParametricShapeTopology2006, luoShapeTopologyOptimization2007,   vandijkLevelsetMethodsStructural2013, wei88lineMATLABCode2018}, are applied to reduce the cost. To further improve the boundary representation, related efforts have focused on the integration of explicit methods~\citep{wangIntegratedDesignStructures2025, vandijkExplicitLevelsetbasedTopology2012}, mesh conformal strategies~\citep{schmidtLevelsetTopologyOptimization2024}, and hierarchical B-splines representation~\citep{noelAdaptiveLevelSet2020a} for better smoothness. 
    
    Many hybrid approaches have also been investigated to leverage the strengths of both SIMP and LSM. In the LSM-AHF framework~\citep{feiLevelSetTopology2025}, boundaries were extracted from SIMP results and further refined by LSM. Other approaches include Hybrid LSM for lattice structures by~\citet{yanHybridLevelSet2024}, the level-set band method by~\citet{weiLevelSetBand2020}, and the level-set-based density method by~\citet{yangLevelSetBased2022}. A recent approach is the cut element framework proposed by~\citet{andreasenLevelSetTopology2020}, which maps nodal density to the level-set interpretation for triangulation. A state-of-the-art approach is the ODE-driven level-set density method (ODE-LSD) by~\citet{liuODEdrivenLevelsetDensity2021a}, which evolves the level-set function (LSF) by the modified optimization criterion, keeping smooth boundaries and hole generation ability while speeding up the computation. Although ODE-LSD produces smooth boundaries, certain artifacts can still emerge due to intrinsic limitations of its underlying density-based formulations. 
    
    
    In the present article, we propose the density-bridged level-set method (DB-LSM), a solving framework that accelerates level-set-based structural optimization by establishing a differentiable mapping bridge between the level-set field and a volume-constrained density field. The major contributions can be summarized as follows: 
    
    \begin{enumerate}[1.]
        \item We introduce a dynamic level-set mapping strategy that employs the target volume fraction as an adaptive threshold, which targets the prescribed mapped-density volume to satisfy the constraint while preserving geometry fidelity.
            
        \item We propose a fully coupled density-bridged level-set updating scheme via sensitivity transfer. By utilizing the aforementioned mapping, this approach reduces the per-iteration computational time cost by 45--62\% in cantilever benchmark compared with classical LSM and achieves accelerated convergence. The gradient-based scheme also preserves intrinsic hole-nucleation capability through sensitivity propagation. Furthermore, it establishes a flexible numerical paradigm that allows the optimization to be conducted in either density or level-set space. 
        
        \item We design a threshold projection filter (TPF) tailored for the density field under the volume-constrained mapping, which correctly preserves the level-set zero iso-surface and accelerates convergence. 
        
        \item We develop an adaptive DB-LSM framework that switches between density-based global exploration and Hamilton-Jacobi (H-J) type level-set local refinement in different stages based on convergence criteria. By incorporating plateau detection and stage control, this framework produces reasonable structures with smooth boundaries under different maximum iteration budgets, offering tunable trade-offs between iteration cost and structural fidelity.
    \end{enumerate}

    
    The remainder of this article is organized as follows. In sections~\ref{sec:theoretical-background}, the formulations of SIMP and LSM are provided, and two optimization solvers are covered. In section~\ref{sec:density-bridged-level-set}, we propose the fundamentals of the density-bridged updating scheme, including volume-constraint-based mapping and two types of sensitivity transfer. Then, the threshold projection filter is introduced. Section~\ref{sec:solving-framework} provides framework implementation techniques and additional level-set regularization. We demonstrate the unique abilities and adaptability of the DB-LSM framework through several benchmarks in section~\ref{sec:numerical-examples}. The framework is also applied on lattice structure connection to illustrate its potential application scope. Conclusions are drawn in section~\ref{sec:conclusion}. 
    
    \section{Preliminaries}\label{sec:theoretical-background} 
    \subsection{SIMP method} \label{sec:simp-optim}
    For a structure in $d$-dimensional space $\mathbb{R}^{d}$, the optimization problem is solved in the continuous design domain $D \subset \mathbb{R}^{d}$, where the material region (or elastic body) is $\Omega \subset D$ with surface $\Gamma$. The SIMP method takes the design field as an element-wise density vector $\boldsymbol{\rho} \in [\rho_{\min}, 1]^{N_{e}}$, where $N_{e}$ is the number of elements, $\rho_e =\rho_{\min}$ denotes the void, $\rho_e =1$ denotes the solid, and $\rho_{\min} > 0$ is a small constant number to prevent the global stiffness matrix from becoming singular. This is known as the Ersatz material model~\citep{dambrineErsatzMaterialApproximation2010, allaireStructuralOptimizationUsing2004}. The effective stiffness is represented through a power-law penalization: 
    
    \begin{equation}
        E(\rho) = \rho^{p} E_0,  \quad  p > 1  
    \end{equation}
    
    \noindent 
    where $E_0$ is the stiffness of the solid material; a typical value of the penalization factor is $p=3.0$, which penalizes intermediate densities. The SIMP problem is stated as:
    
    \begin{equation}
        \begin{aligned} \label{eq:simp-optim}
            \text{minimize} \quad & J(\boldsymbol{\rho}) =  \boldsymbol{u}^{T} \mathbf{K}(\boldsymbol{\rho}) \boldsymbol{u} =  \sum_{e=1}^{N_{e}} (\rho_{e})^{p} \boldsymbol{u}_{e}^{T} \mathbf{k}_{0} \boldsymbol{u}_{e} \\
            \text{s.t.}  \quad  & \mathbf{K}(\boldsymbol{\rho}) \boldsymbol{u} = \mathbf{F}  \\
            & \frac{1}{V_{\Omega}} \sum_{i \in  N_{e}} \rho_{i} v_{i } \leq  V_{f}  \\
            & 0 \leq  \rho_{\min} \leq  \rho_{i} \leq  1 \qquad \forall i \in  N_{e}
        \end{aligned} 
    \end{equation}
    
    \noindent 
    where $\mathbf{K}$ and $\mathbf{F}$ are the global stiffness matrix and the fixed force vector. $V_{\Omega} = \sum_{i \in N_{e}} v_{i}$ is the discrete form of design region volume, and $V_{f}$ is the target volume fraction. Such an optimization problem is solved by optimizers in section~\ref{sec:optim-solvers}.
    
\subsection{Level set method} \label{sec:level-set-optim}
    
    LSM represents the structural boundary implicitly by a spatially varying LSF $\phi: D  \to \mathbb{R}$, which partitions the material and void domain by the sign of $\phi$. The LSF is defined as: 
    
    \begin{equation}
        \begin{cases} \label{eq:level-set-definition}
            \phi(\boldsymbol{x}) > 0,  & \forall \boldsymbol{x} \in \Omega \backslash  \partial \Omega  \space \text{ (solid)}\\
            \phi(\boldsymbol{x}) = 0,  & \forall \boldsymbol{x} \in \partial \Omega \cap D \space   \text{ (boundary)} \\   
            \phi(\boldsymbol{x}) < 0, & \forall \boldsymbol{x} \in D \backslash \Omega \space  \text{ (void)} 
        \end{cases} 
    \end{equation}
    
    
    Typically, the conventional level-set method uses the negated SDF~\citep{allaireShapeOptimizationLevel2014} as the level-set function, but recent work shows that regularization can effectively address spurious oscillations inherent in classical LSM and stabilize the topological results~\citep{schmidtLevelsetTopologyOptimization2024, noelAdaptiveLevelSet2020a}. 
    
    The boundary evolves according to the velocity function $\boldsymbol{V}$ governed by an H-J equation:
     
    \begin{equation} \label{eq:hamilton-jacobi}
        \begin{aligned}
            & \boldsymbol{V}_n \equiv - \boldsymbol{V} \cdot N(\boldsymbol{x}) =  \frac{\mathrm{d}\boldsymbol{x}}{\mathrm{d}t} \cdot \left( -\frac{\nabla \phi}{|\nabla \phi|}\right) \\ 
            & \frac{ \partial \phi (\boldsymbol{x},t) }{ \partial t } = \boldsymbol{V}_{n} |\nabla \phi| 
        \end{aligned}
    \end{equation}
    
    \noindent
    where $N=\nabla\phi/|\nabla\phi|$ is the inward unit normal to the design interface. To determine the boundary evolution speed $\boldsymbol{V}$, we can utilize the shape sensitivity density $\beta_{J}$, which is generally computed as:

    \begin{equation}\label{eq:shape-sens-full}
        \beta_{J}(\boldsymbol{u}, \boldsymbol{w},  \phi) = F(\boldsymbol{u}) + \boldsymbol{b} \cdot \boldsymbol{w} - (\boldsymbol{\tau} \cdot \boldsymbol{w}) \nabla \cdot \left(\frac{\nabla \phi}{|\nabla \phi|}\right) - E_{ijkl} \varepsilon_{ij}(\boldsymbol{u}) \varepsilon_{kl}(\boldsymbol{w})
    \end{equation}
    
    \noindent
    where $\boldsymbol{w}$ is the adjoint displacement~\citep{wangLevelSetMethod2003}. The velocity $\boldsymbol{V}_{n}$ in Eq.~\ref{eq:hamilton-jacobi} can be computed by: 
    
    \begin{equation}\label{eq:lsm-velocity-function}
        \boldsymbol{V}_{n} =  - \mathscr{M}^{-2} (\beta_{J} + \Lambda_{V}) 
    \end{equation}
    
    \noindent
    where $\mathscr{M}$ is the regularization factor in LSM. $\Lambda_{V}$ is the Lagrange multiplier to ensure the volume constraint is satisfied during the iterations. 
    
    \subsection{Numerical optimization solvers} \label{sec:optim-solvers}

	The solution of an optimization problem requires a specific scheme to update the design variables according to its derivative, and we refer to such a scheme as a \textit{solver}. To enforce the numerical bounds on design variables, in the following derivations, we define the clamping operator: 
	\begin{equation}
		\operatorname{clamp}(x; a, b) = \max\{a, \min\{x, b\}\}, \qquad a \le b 
	\end{equation} 
    
    We consider two solvers in this work. The optimality criterion (OC)~\citep{sigmund99LineTopology2001} rule reads:
    
    \begin{equation}\label{eq:simp-lagrange}
        \rho_{e}^{\text{new}} = \operatorname{clamp}\left(\rho \cdot B_{e}^{\mu}; \rho^{L}, \rho^{H}\right) \qquad  B_{e}  = - \frac{1}{\Lambda_{\text{oc}}v_{e}}\frac{\partial J }{\partial \rho_e} 
    \end{equation} 
    
    \noindent 
	where $\mu = 1/2$, $\rho^{L}_{e} = \max(\rho_{\min}, \rho_e - m)$,  $\rho^{H}_{e} = \min(\rho_{\max}, \rho_{e} + m)$. $m > 0$ is the move limit, $\Lambda_{\text{OC}}$ is the Lagrange multiplier for the volume constraint, which is determined by an asymptotic-based method rather than classical bisection; the details can be found in the source code.
    
    The method of moving asymptotes (MMA)~\citep{svanbergMethodMovingAsymptotes1987, deetmanGCMMAMMAPythonPythonImplementation2025} is another general gradient-based solver based on a convex approximation. For $n$ variables and $m$ constraints, the problem can be given as follows: 
    \begin{equation}
        \begin{aligned}
            \min_{\xi} \quad & \mathcal{J}(\xi) \\
            \text{s.t.} \quad & g_i(\xi) \leq \hat{g}_i \qquad i = 1, \dots, m \\
            & \underline{\xi}_j \leq \xi_j \leq \overline{\xi}_j \quad j = 1, \dots, n
        \end{aligned} 
    \end{equation}
    
    \noindent 
    where $\mathcal{J}$ is the objective, $g_{i}$ are general smooth inequality constraints with upper bounds $\hat{g}_i$, and $\xi_{j}$ are design variables with value constraint $[\underline{\xi}_{j}, \overline{\xi}_{j}]$. 
    
    Since $\Lambda_{\text{OC}}$ is defined solely in density space, the OC solver is restricted to the density space. Unlike OC, the MMA solver can accommodate any objective function and its gradient. Therefore, we can also use the LSF values as the design variables and supply the derivative w.r.t. $\phi$ to it. To adapt to different solvers, we design distinct sensitivity transfer mechanisms in section~\ref{sec:sensitivity-analysis} for both spaces.  
    
	\section{Bridging the level-set and density fields}\label{sec:density-bridged-level-set}      
    
    \subsection{Volume-constraint-based mapping} \label{sec:volume-constraint-based-mapping}
    
    We propose a volume-constraint-based mapping function to bridge the level-set and density fields. The motivation arises from an observation of inherent topological flexibility in density-based frameworks. Although often initialized with a full gray field, we find that across varying gray-scale distributions -- even on a discrete initialization typical of level-set methods -- the density method can still converge to a structurally sound topology. This demonstrates its flexibility with respect to gray-scale distributions and strong capacity for optimum search in high-fidelity structural synthesis, and also suggests that we can harness the density field $\rho$ as a carrier for the evolution of the LSF $\phi$.
    
    In order to map the level-set field to the density field, we need to ensure the LSF is defined in a certain range. This work adopts a mesh-size-dependent regularization approach similar to side-length-based normalization in~\citet{andreasenLevelSetTopology2020} to make sure the LSF is defined in $[-1, 1]$, establishing numerical stability and maintaining robust interfaces throughout the process. 
    
    \begin{equation}
        \phi = \operatorname{clamp} \left(\frac{-\text{SDF}(x)}{\kappa \cdot h_{\min}}; -1 , 1 \right)
    \end{equation}
    
    \noindent 
    where typically $\kappa \in [3, 5]$ is a scaling coefficient that defines the width of the transition region, and $h_{\min}$ is the minimum element diameter, defined as: 
    
    \begin{equation}
        h_{\min} = \min_{e \in \mathcal{T}} h_{e} 
    \end{equation}

    \noindent 
    where $h_{e}$ denotes the diameter of element $e$ and $\mathcal{T}$ is the finite element mesh. The normalization factor $\kappa$ defines the bandwidth of the initial gray region; a larger width makes material reduction and boundary evolution more aggressive. The gray region band, together with density penalization, acts as an implicit regularization of topological complexity; smaller $\kappa$ often preserves finer structural features.
    
    To facilitate a differentiable transition from implicit level-set representation to physical material distribution, we define a mapping function $\rho = \mathcal{H}(\phi)$. To ensure the optimization process remains robust and physically grounded across both fields, the mapping must satisfy the following principles: 
    
    \begin{enumerate}[1.]
        \item Geometric consistency (Boundary preservation): The mapping function $\mathcal{H}$ must ensure that the structural interface defined by the zero-level set of $\phi$ coincides with a specific iso-density threshold $\theta \in (0, 1)$, i.e., $\forall \phi \in [-1, 1]$, $\mathcal{H}$ satisfies: 
        
        \begin{equation}\label{eq:mapping-condition}
            \begin{cases}
                \mathcal{H} (\phi) < \theta  &   \phi < 0 \\
                \mathcal{H} (\phi) = \theta  &   \phi = 0 \\ 
                \mathcal{H} (\phi) > \theta  &   \phi >  0 
            \end{cases}
        \end{equation}
        
        \noindent
        where $\theta$ is the threshold between solid and void. This ensures that the topological evolution of the level-set function is accurately reflected in the density field without geometric drift. 
        
        \item Physical admissibility: The mapped density should be physically meaningful; the density field should be strictly bounded within $[\rho_{\min}, \rho_{\max}]$. Here, $\rho_{\min} > 0$ is defined in section~\ref{sec:theoretical-background}, and $\rho_{\max} \leq 1$ is the upper bound of the physical density.
        
        \item Volume compatibility: The volume constraint should be satisfied after mapping to the density field: 
        \begin{equation}
            \frac{1}{|D|}\int_{D} \mathcal{H} (\phi) \,d\Omega  = V_{f}
        \end{equation}
        
        \noindent
        where $|D| = \int_{D} d\Omega$ is the Lebesgue measure of the design domain, and $V_{f}$ is defined in section~\ref{sec:theoretical-background}.
    \end{enumerate} 
    
\begin{figure}[htbp]
        \centering
        \includegraphics[width=0.95\linewidth]{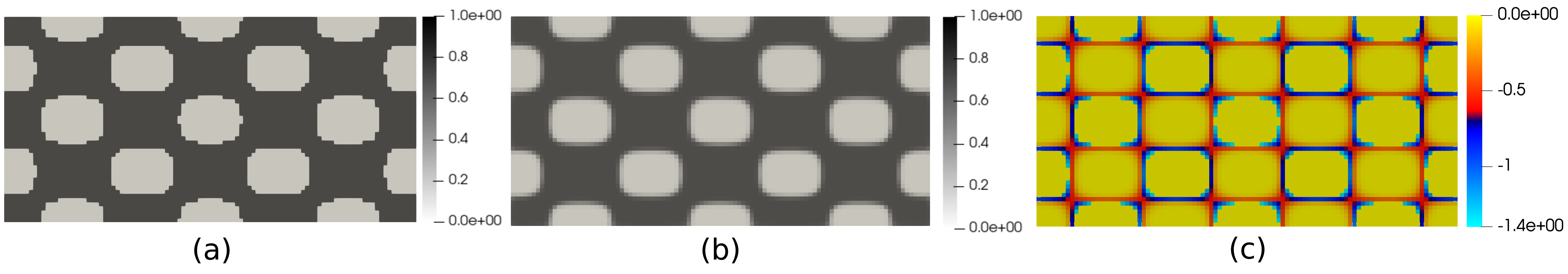}
        \caption{Illustration of the volume-constraint mapping $\mathcal{H}(\phi, \alpha, \beta, \gamma)$: 
            (a) target density field $\rho$ computed from the direct level-set initialization; 
            (b) mapped density $\mathcal{H}(\phi, \alpha, \beta, \gamma)$ from the normalized level-set; 
            (c) sensitivity field $\partial \mathcal{H}/\partial\phi$ of the mapping.}
        \label{fig:mapping_illustration} 
    \end{figure}

    To satisfy the above requirements, $\mathcal{H}$ is designed to map the LSF to the same geometry with an initial density state satisfying the volume constraint, as shown in Fig.~\ref{fig:mapping_illustration}. The mapped density field $\tilde{\rho}$ is defined as:
    
    \begin{equation} \label{eq:density-equation}
       \tilde{\rho}(\phi,\alpha, \beta, \gamma) =  \operatorname{clamp} ( \mathcal{H} (\phi,\alpha, \beta, \gamma); \rho_{\min}, \rho_{\max})
    \end{equation}
    
    \noindent
    where $\mathcal{H}$ is the unclamped mapping function. Here we set $\rho_{\max} =1-\epsilon$, where $\epsilon$ is a small positive constant satisfying $\epsilon \ll 1$ introduced to prevent possible numerical singularities. 
    
    \begin{remark}
        For simplicity, the same symbol $\epsilon$ is used throughout to denote small positive numerical constants. Its value may vary between occurrences, but each chosen value should be sufficient to maintain numerical stability and remain sufficiently small across all cases. 
    \end{remark}
    
    The volume-constraint mapping function $\mathcal{H}$ is defined as: 
    
    \begin{equation} \label{eq:mapping_func}
        \begin{aligned}
            \mathcal{H} (\phi,\alpha, \beta, \gamma) & = 
            \alpha\frac{1}{1 + \gamma e^{-\beta \phi}} \\ 
            \text{where} \qquad  \gamma & =  \frac{\alpha}{V_{f}} - 1  \\
            V_{f} + \delta_{m} & \leq \alpha  \leq 1 
        \end{aligned}
    \end{equation}
    
    \noindent
    where $\alpha$ is a dynamic scale parameter, $\beta$ controls the steepness of the transition, and $\gamma$ is the threshold parameter, determined by $\alpha$ and the target volume fraction $V_{f}$. The variable $\phi$ represents the normalized level-set function, and $\delta_{m}$ is a small exclusion margin. A practical case is to start with $\beta = \beta_{0} \in [8, 10]$ and $\delta_{m} = 0.05$, as discussed in Remark~\ref{rem:delta_value}. 
    
    To simplify subsequent derivations, integrals and derivatives are computed using $\mathcal{H}$ directly rather than the clamped physical density $\tilde{\rho}$, which only change $\mathcal{H}$ when it falls outside the $[\rho_{\min}, \rho_{\max}]$. This is justified since in practical cases where the void region does not dominate, the discrepancy is negligible.  
    
    The parameter $\alpha$ in Eq.~\ref{eq:mapping_func} is dynamically computed from $\phi$. To find an appropriate $\alpha$, we define the mapped volume of the domain as $\tilde{\mathcal{V}}$. To simplify some derivations, we define $\mathcal{V}$ as the unthresholded volume: 
    
    \begin{equation}
        \mathcal{V} = \int_{D}  \mathcal{H} (\phi, \alpha, \beta, \gamma) d \Omega   \qquad \tilde{\mathcal{V}} = \int_{D} \tilde{\rho}(\phi, \alpha, \beta, \gamma)  d \Omega 
    \end{equation}
    
    \noindent
    where $\mathcal{V}$ and $\mathcal{\tilde{V}}$ are interchangeable when $\rho_{\min} \ll 1$. Since varying $\alpha$ only changes the mapped volume within a finite range, we also define the upper and lower bounds of $\mathcal{V}$ and the target volume:
    
    \begin{equation} \label{eq:volume_objective_bisection}
        \begin{aligned}
        & \mathcal{V}_{\text{up}} = \mathcal{V}\Big|_{\alpha =1} = \int_{D} \mathcal{H} \left(\phi, 1, \beta, \frac{1 - V_{f}}{V_{f}}\right) d \Omega  \\
        & \mathcal{V}_{\text{low}} = \mathcal{V}\Big|_{\alpha= V_{f} + \delta_{m}} = \int_{D} \mathcal{H} \left(\phi, V_{f} + \delta_{m}, \beta, \frac{\delta_{m}}{V_{f}}\right) d \Omega \\          
        & \mathcal{V}_{\text{obj}} = \int_{D} V_{f} d\Omega = V_{f} |D|  
        \end{aligned}
    \end{equation}

    \noindent
    here, we choose $\alpha$ so that the mapped volume equals the target when it is inside the bounds. Otherwise, we set $\alpha$ to the corresponding endpoint, $V_{f}+\delta_{m}$ or $1$.
    
    \begin{equation} \label{eq:alpha_cases} 
        \alpha = \begin{cases}
            V_{f} + \delta_{m} & \mathcal{V}_{\text{obj}} \leq \mathcal{V}_{\text{low}} \\
            \alpha_{0}, \quad \text{s.t. } \mathcal{V}(\alpha_{0}) = \mathcal{V}_{\text{obj}}  & \mathcal{V}_{\text{low}} < \mathcal{V}_{\text{obj}} \leq \mathcal{V}_{\text{up}}\\[2pt]
            1, & \mathcal{V}_{\text{up}} < \mathcal{V}_{\text{obj}}
        \end{cases}
    \end{equation} 
    
\begin{figure}[htbp]
        \centering
        \includegraphics[width=0.7\linewidth]{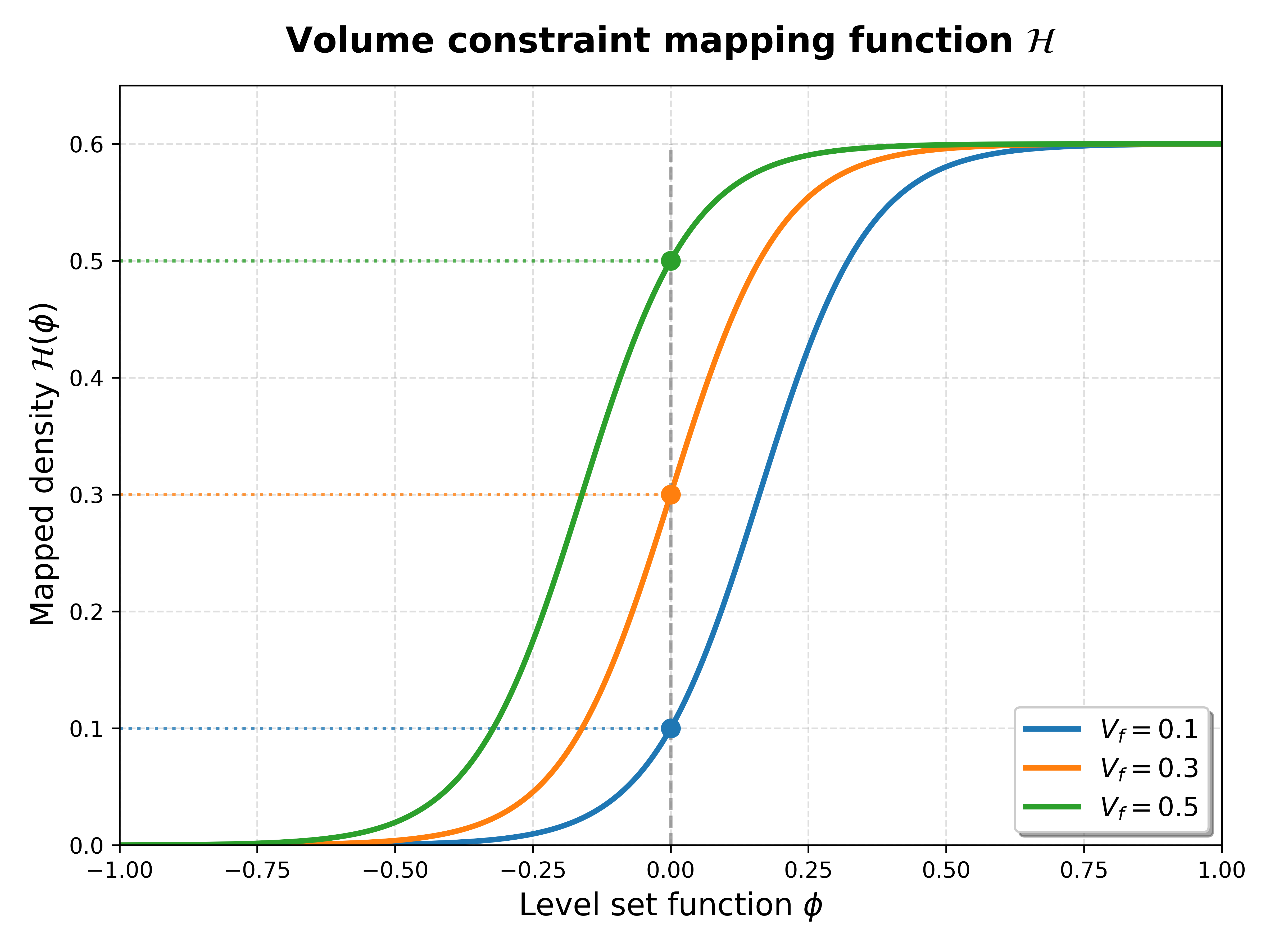}
        \caption{The density-mapping function ($\alpha$ = 0.6)}
        \label{fig:volume-mapping}
    \end{figure}

    We note here that $\mathcal{H}$ is a Heaviside-like function with threshold $\mathcal{H}(0) = V_{f}$, as shown in Fig.~\ref{fig:volume-mapping}. Parameter $\alpha$ can be found by a bisection algorithm.

    \begin{remark}[Choice of exclusion margin $\delta_{m}$]\label{rem:delta_value}
            
        In Eq.~\ref{eq:mapping_func}, $\delta_{m}$ is a small margin to promote the  monotonicity of function $\mathcal{V}(\alpha)$ with respect to $\alpha$ over its domain $[V_{f}+\delta_{m}, 1]$. 
        
        Appendix~\ref{app:exclusion-margin-proof} gives the following estimate for choosing $\delta_{m}$ so that $\mathcal{V}(\alpha)$ is monotonic:
        
        \begin{equation} \label{eq:alpha-monotonicity}
            \delta_{m} > V_{f} \sqrt{\frac{r_s}{2\beta}}, 
            \qquad r_s = \frac{|\partial\Omega_\Gamma|}{V_{\mathrm{solid}}}
        \end{equation}
        
        \noindent 
        where $V_{\mathrm{solid}} = \sum_{e} v_{e}\Big|_{\partial\mathcal{H}_{e}/\partial\alpha\approx 1}$. Although $V_{\mathrm{solid}}$ can become 0 when $\kappa$ is large, $V_{\mathrm{solid}}$ can often be relaxed to $|\Omega|$, and Eq.~\ref{eq:alpha-monotonicity} is just a reference for setting $\delta_{m}$, the monotonicity of $\alpha$ might not be strictly required. 
        
        The derivation of the above equation can be found in appendix~\ref{app:exclusion-margin-proof}, and in a practical case, for $V_{f} = 0.4$, $r_{s} < 0.1$ and $\beta \geq 8$, this yields $\delta_{m, \min} \approx 0.0316$, and $\delta_{m} = 0.05$ is adopted as a conservative margin.
    \end{remark}
    
    \begin{remark}[Initial condition]
        For a feasible $\alpha \in [V_{f} + \delta_{m}, 1]$ to exist in Eq.~\ref{eq:alpha_cases}, the solid region should satisfy $\mathcal{V}_{\text{low}} < \mathcal{V}_{\text{obj}} \leq \mathcal{V}_{\text{up}}$ during iteration. To give a selection guideline for the initial condition, we can neglect the transition region (taking $\beta \to \infty$). Then this condition reduces to:         
        \begin{equation}
            V_{f} |D| \leq |\Omega_{s}| < \frac{V_{f}}{V_{f} + \delta_{m}} |D| 
        \end{equation}
        
        \noindent 
        where $|\Omega_{s}|= \int_{D}\boldsymbol{1}_{\{\phi > 0\}} d\Omega$ is the volume of the solid region. When $|\Omega_s|$ exceeds the bounds, $\alpha$ is clipped to ensure the density field is physically meaningful. Since the gradient of $\mathcal{H}$ is preserved, once $\mathcal{V}_{\text{obj}}$ remains close to  $[\mathcal{V}_{\text{low}}, \mathcal{V}_{\text{up}}]$, the volume can be corrected automatically during the subsequent optimizations. The practical initial requirements can be relaxed for initialization, giving:
        
        \begin{equation}
            V_{f} |D| \leq |\Omega_{s}^{(0)}| \leq |D| 
        \end{equation} 
        
    \end{remark}
    
\subsection{Sensitivity analysis} \label{sec:sensitivity-analysis}
    \subsubsection{Intermediate derivatives}
    During the optimization process, the objective representation should be consistently defined by the mapped density, yielding a unified representation through the density and level-set fields, given as:
    
    \begin{equation} 
        \begin{aligned}\label{eq:unified-objective}
            \text{minimize:} \qquad & J(\mathbf{u}) = \int_{D} F(\mathbf{u}) \,d\Omega  \\
            \text{subject to:} \qquad & \int_{D} E_{ijkl}(\tilde{\rho}(\phi)) \varepsilon_{ij}(\mathbf{u}) \varepsilon_{kl}(\mathbf{v})\,d\Omega = \int_{D}  \mathbf{p} \cdot \mathbf{v} \,d\Omega + \int_{\partial D_t} \boldsymbol{\tau} \cdot \mathbf{v}\,dS \quad \forall \mathbf{v} \in V  \\
            & \mathbf{u}\big|_{\partial D_u} = \mathbf{u}_0  \\
            & \alpha \text{ is determined by Eq.~\eqref{eq:alpha_cases}}
        \end{aligned}
    \end{equation}
    
    Here $\partial D_t$ is the prescribed traction boundary of the fixed computational domain $D$. To update the LSF, we utilize the sensitivity of the objective function with respect to the mapped density $\tilde{\rho}_e$, which takes the standard SIMP form:
    
    \begin{equation} \label{transfer-derivative-density}
        \frac{\partial J}{\partial \tilde{\rho}_{e}} = - p \tilde{\rho}_{e}^{p-1} \boldsymbol{u}_{e}^{T} \boldsymbol{k}_{0} \boldsymbol{u}_{e} 
    \end{equation}
    
    The derivative of the mapped value $\mathcal{H}$ with respect to $\phi$  on each element is given by:
    
    \begin{equation} \label{transfer-derivative-levelset}
        \frac{ \partial \mathcal{H}  }{ \partial \phi } =  \frac{\alpha \beta \gamma  e^{-\beta \phi}}{(1 + \gamma e^{- \beta \phi})^{2}}  
    \end{equation}
    
    To compute the diagonal derivative for an interior root with $\partial \mathcal{V}/\partial \alpha \neq 0$ of the mapping function with respect to $\phi$, the derivative of $\alpha$ with respect to $\phi$ should also be considered:
    
    \begin{equation} \label{eq:constraint-derivative}
        \frac{\mathrm{d} \mathcal{H}}{\mathrm{d} \phi_{e}} = \frac{ \partial \mathcal{H} }{ \partial \phi_{e} } +  \frac{ \partial \mathcal{H} }{ \partial \alpha } \frac{ \partial \alpha }{ \partial \phi_{e} } = \frac{\partial \mathcal{H}}{\partial \phi_e}\left[1 - \frac{v_e\,\dfrac{\mathcal{H}_{e}^2}{\alpha^2}(1-e^{-\beta\phi_e})}{\displaystyle\sum_{k \in N_{e}}  v_k \frac{\mathcal{H}_k^2}{\alpha^2}(1-e^{-\beta\phi_k})}\right] 
    \end{equation}
    
    In the derivations below, the numerical sensitivity transfers neglect the dependence of $\alpha$ on the level-set field.
    
    
    To avoid numerical issues caused by gradient vanishing when $|\phi| \to 1$, we also apply the following gradient clipping:
    
    \begin{equation} \label{eq:graident-clipping}
        \begin{aligned}
            & \phi_{\epsilon}^{-} =  \mathcal{H}^{-1}(\epsilon\alpha ), \qquad \phi_{\epsilon}^{+} = \mathcal{H}^{-1}((1- \epsilon)\alpha) \\
            & \left.\frac{\partial\mathcal{H}}{\partial\phi}\right|_{\text{clamp}} = \left.\frac{\partial\mathcal{H}}{\partial\phi}\right|_{\phi=\operatorname{clamp}(\phi;\phi_{\epsilon}^{-},\phi_{\epsilon}^{+})}
        \end{aligned}
    \end{equation}
    
    \noindent 
    where practically $\epsilon = 0.05$. The maximum of Eq.~\ref{eq:graident-clipping} is reached at $\phi^{*} = \frac{1}{\beta} \ln \gamma$, which equals $\frac{\alpha \beta}{4}$. When $\beta$ becomes large, this gradient explodes and causes transfer issues. We normalize it to $(0, 1]$ for the gradient transfer, defined as: 
    
    \begin{equation} \label{eq:transfer-derivative-levelset-nom}
        \widehat{\frac{\partial\mathcal{H}}{\partial\phi}} = \frac{4}{\alpha\beta} \cdot \frac{\partial\mathcal{H}}{\partial\phi} \Big|_{\text{clamp}} 
    \end{equation}
    
    By combining the above derivatives and proper sensitivity transfer techniques, the LSF $\phi$ can be updated by working on either the density field or the LSF field, thus supporting the update process of different optimization solvers. 
    
    
    \subsubsection{Element-wise sensitivity transfer} \label{sec:element-wise-transfer}
    
    As discussed in section~\ref{sec:optim-solvers}, some optimization solvers work directly on the density field $\tilde{\rho}$, requiring $\partial J/\partial \tilde{\rho}$ rather than $\partial J/\partial \phi$. The resulting update $\Delta \tilde{\rho}$ can be transferred to the level-set field via element-wise inverse mapping. However, directly dividing by $\frac{\partial \mathcal{H}}{\partial \phi}$ is unstable in plateau regions, where the derivative vanishes and density updates produce large, unphysical $\Delta  \phi$. We therefore introduce a boundary factor:
    
    \begin{equation} \label{eq:boundary-factor}
        \mathcal{B}(\phi) = \frac{4 e^{- \beta \phi}}{ (1 + e^{- \beta \phi})^{2}}
    \end{equation}
    
    \noindent 
    which localizes the update to a banded region near the structural interface and suppresses the contributions from bulk regions. The element-wise sensitivity transfer is defined as:  
    
    \begin{equation}
        \Delta  \phi_{e} = \mathcal{B} (\phi_{e}) \cdot \frac{\Delta  \tilde{\rho}_{e}}{\left.\widehat{\frac{ \partial \mathcal{H} }{ \partial \phi }} \right|_{e}}  
    \end{equation}
    
    The level set is subsequently updated as $\phi^{(k+1)} = \operatorname{clamp}(\phi^{(k)} + \Delta \phi_{e}; -1 , 1)$. Note here that the normalization in Eq.~\ref{eq:transfer-derivative-levelset-nom} can prevent vanishing gradients when $\frac{\partial \mathcal{H}}{\partial \phi}$ becomes small at high $\beta$, which would otherwise impede boundary motion within the interface band. 
    
    Since the  mapping targets the prescribed volume in the density space, the convergence of the solid region relies heavily on the natural polarization of the density field under SIMP penalization, which drives the elements toward solid or void states. While element-wise transfer is straightforward and performs well on many standard benchmarks, the convergence is not guaranteed for all problems. We propose a gradient-based sensitivity transfer in the following section, which explicitly uses the solid region as a constraint for better robustness.  
    
    \subsubsection{Gradient-based sensitivity transfer} 
    
    For general gradient-based solvers like MMA, either the density or the LSF can serve as the design variable. When working on the LSF field, the sensitivities are mapped using the chain rule. Since $\alpha$ is obtained via dynamic bisection, the gradient-based sensitivity transfer for the objective $J$ is defined through the chain-rule derivative:
    
    \begin{equation}\label{eq:objective-gradient-derivative-transfer}
        \frac{\mathrm{d}J}{\mathrm{d}\phi_{e}} = \sum_{k=1}^{N_{e}} \frac{\partial J}{\partial\tilde{\rho}_{k}} \frac{\mathrm{d}\tilde{\rho}_{k}}{\mathrm{d}\phi_{e}} 
    \end{equation}
    
    To ensure that the enclosed volume of the level set converges, the solid fraction is defined as the proportion of the solid region in the entire design domain, i.e.,  
    
    \begin{equation} \label{eq:solid-fraction} 
        V_{s} = \frac{|\Omega_{s}|}{|D|} = \frac{1}{|D|}\int_D \mathbf{1}(\phi)\, d\Omega,
    \end{equation}
    
    Since the final density ranges over $\rho \in [0, 1]$ whereas the mapped density ranges over $\tilde{\rho} \in [0, \alpha]$, and the density mapping already targets the prescribed volume, enforcing the  volume constraint directly on $\tilde{\rho}$ in MMA can slow down or even stall the convergence. Therefore, we impose the constraint on the mapped solid fraction, where $\mathbf{1}(\phi)$ in Eq.~\ref{eq:solid-fraction} is replaced with $\mathcal{H}_{g} (\phi)$: 
    
    \begin{equation} \label{eq:gradient-transfer-volume-constraint}
        c = \frac{1}{V_{\Omega}} \int_{D} \mathcal{H}_{g} (\phi) d \Omega - \hat{V}_{f}
    \end{equation} 
    
    \noindent 
    where, similar to~\citet{liuODEdrivenLevelsetDensity2021a}, $\hat{V}_{f}$ is a progressive volume fraction constraint that decreases to $V_{f}$ during iteration, which is  $\hat{V}_{f} = V_{f} + (\frac{|\Omega_{0}|}{|D|} - V_{f}) \cdot \max\!\left(1 - \frac{k}{k^{\mathrm{th}}},\, 0\right)$, where $k^{\mathrm{th}}$ is an iteration threshold to enforce the true volume constraint. $\Omega_{0}$ is the initial solid region, and $\mathcal{H}_{g}$ is defined as: 
    
    \begin{equation}
        \mathcal{H}_{g} (\phi) = \mathcal{H} (\alpha = 1, \beta = \beta_{0}, \phi) 
    \end{equation}
    
    \noindent
    where $\beta = \beta_{0}$ is applied to stabilize the gradient of the constraint.
    
    Since the mapping function we use in Eq.~\ref{eq:mapping_func} is asymmetric, the gradient $\frac{\mathrm{d} \mathcal{H}}{\mathrm{d} \phi_{e}}$ concentrates to one side when the steepness $\beta$ becomes high, and the concentrated gradient can also destabilize the MMA solver. To prevent this, we use the boundary factor with fixed steepness  $\mathcal{B}_{g} = \mathcal{B} (\beta = \beta_{0})$ as an approximation of the normalized gradient with low steepness $\widehat{\frac{ \partial \mathcal{H} (\beta = \beta_{0})}{ \partial \phi }}$ to replace $\frac{\mathrm{d} \mathcal{H}}{\mathrm{d} \phi_e}$ in numerical implementation. In the MMA implementation, $c \leq 0$ is applied, we also use the same boundary factor to approximate the objective and constraint sensitivities. The resulting approximate Lagrangian gradient is given below.
    
    \begin{equation}\label{eq:drv-nom-kkt-condition}
        \left(\widetilde{\nabla}_{\phi}\mathcal{L}\right)_{e} = \left(\frac{ \partial J }{ \partial \tilde{\rho}_{e}} + \Lambda \frac{v_{e}}{V_{\Omega}} \right) \mathcal{B}_{g} 
    \end{equation}
    
    To complete the optimization problem setup for the MMA solver, we also need to provide the sensitivity of the constraint $c$.
    
    \begin{equation}\label{eq:discrete-volume-contraint-drv}
        \frac{\mathrm{d} c}{\mathrm{d} \phi_{e}} = \frac{v_{e}}{V_{\Omega}} \frac{\partial \mathcal{H}_{g}}{\partial \phi}
    \end{equation}
    
    The exact sensitivity follows from this chain rule. However, in the numerical implementation, for consistency with the objective gradient, the same $\mathcal{B}_{g}$ is also applied to substitute the term $\frac{\partial \mathcal{H}_{g}}{\partial \phi}$. 
    
    \begin{remark}
    	We do not employ a progressive volume schedule in the code implementation. Instead, the target is fixed at $\hat{V}_{f} = V_{f}$ throughout, and an adjustable auxiliary penalty of the MMA optimizer is tuned per problem to control the rate at which the solid fraction decreases steadily towards the target. With an appropriate penalty, MMA enforces this constraint progressively without requiring an explicit volume schedule. 
    \end{remark}
    
    
    \subsection{Threshold projection filter}  \label{sec:threshold-projection-filter}
        SIMP topology optimization lacks a solution in its general continuum setting~\citep{bendsoeTopologyOptimizationTheory2004}. Because it is typically performed on discrete elements, the solution often depends on mesh refinement. Furthermore, some numerical instabilities, such as oscillations and checkerboard patterns, are also inevitable~\citep{andreasenLevelSetTopology2020}. Therefore, smoothing is necessary to ensure both the existence of a solution and mesh independence~\citep{bourdinFiltersTopologyOptimization2001, sigmund99LineTopology2001}. Density filtering is a common technique for restricting gradients and maintaining the smoothness of the result. An effective filter not only ensures stability but also improves the fidelity of the results. 
        
        Convolution-type smoothing filters are widely employed in topology optimization~\citep{sigmund99LineTopology2001, andreasenLevelSetTopology2020}. The form of such a filter is given as: 
        \begin{equation} \label{eq:convolutional-type-filter}
            \hat{\rho}_{j} = \frac{\sum_{i \in N_{A, j}} w(\boldsymbol{x}_{i}) v_{i} \tilde{\rho}_{i}}{\sum_{i \in N_{A, j}}  w(\boldsymbol{x}_{i}) v_{i}} \\ 
        \end{equation}
        
        \noindent 
        where $N_{A, j}$ is the number of neighborhood elements within the filter radius $r$, and $w(\boldsymbol{x}_{i})$ is a weighting function, often defined by the distance between two nodal points or element centroids as $w_{i} = (r - |\boldsymbol{x}_{i} - \boldsymbol{x}_{j}|)^{\ell}$. This filter is applied not only in the density field~\citep{guestAchievingMinimumLength2004, lazarovFiltersTopologyOptimization2010}, but also as a sensitivity filter in both SIMP and level-set methods~\citep{zhuFilterShapeSensitivity2015}. $\ell = 1.0$ is used in our implementation.
        
        The projection filter~\citep{wangProjectionMethodsConvergence2011, andreasenLevelSetTopology2020} can produce smooth material boundaries and suppress localized features while accelerating convergence. Its standard form is given as: 
        
        \begin{equation}
            \mathcal{F}_{p}(s) = \frac{\tanh (\beta_{p} \eta_{p} ) +  \tanh (\beta_{p} (s - \eta_{p}))}{\tanh (\beta_{p} \eta_{p} ) + \tanh (\beta_{p} ( 1- \eta_{p} ))} 
        \end{equation}
        
        When $\eta_{p} = 0.5$, this filter is centered at the midpoint $(0.5, 0.5)$ of the density range, which coincides with the solid-void threshold in conventional density-based topology optimization. Consequently, the filter correctly preserves the material interface only when the threshold is fixed at $\theta = 0.5$. However, for $\eta_{p} \neq 0.5$, the projection shifts away from the interface and no longer preserves the iso-surface after smoothing. This limitation makes the standard projection filter incompatible with the volume-constrained mapping, where the effective threshold is defined as $\theta = V_{f}$.  
        
        To address this, we propose a threshold projection filter to generalize this projection to arbitrary interface thresholds, defined as: 
        
        \begin{equation} \label{eq:threshold-proj-filter}
        \mathcal{F}(s) = \hat{s} = \frac{\eta_{t} \varsigma  (\beta_{t} ( s - \eta_{t} + \delta_{\mathrm{tpf}})) }{1 -\eta_{t}  + (2 \eta_{t} - 1 ) \varsigma (\beta_{t} (s - \eta_{t} + \delta_{\mathrm{tpf}} ))}
        \end{equation}
        
        \noindent 
        where $\beta_{t}$ is the steepness of the projection filter. We note that setting it too high can lead to instabilities and unnatural holes; a practical case is to use $\beta_{t} = 5$. $\eta_{t}$ is the solid-void threshold. For compatibility with our mapping, $\eta_{t}$ is set to $V_{f}$. $\delta_{\mathrm{tpf}}$ is the offset setting, with $\delta_{\mathrm{tpf}} > 0$ for dilation and $\delta_{\mathrm{tpf}} < 0$ for erosion. $\varsigma(\cdot)$ is the sigmoid function, defined as: 
        
        \begin{equation}
            \varsigma (x) = \frac{1}{1 + e^{-x}}    
        \end{equation} 
        
        The TPF satisfies $\mathcal{F}(\eta_{t} = \theta,  \delta_{\mathrm{tpf}} = 0) = \theta$,  keeping the interface intact after projection. We note that for consistency in both the density and level-set fields, we do not use dilation and erosion to prevent thin features as in~\citet{andreasenLevelSetTopology2020} and keep $\delta_{\mathrm{tpf}} = 0$ throughout the iterations.
        
        After applying the filter to the mapped density field, the sensitivity of an arbitrary objective function $\mathcal{J}$ with respect to $s$  is given as: 
        
        \begin{equation} \label{eq:projected-sensitivity}
            \frac{ \partial \mathcal{J} }{ \partial s } = \frac{ \partial \mathcal{J} }{ \partial \hat{s} } \frac{ \partial \mathcal{F} }{ \partial s } 
        \end{equation} 
        
        The term $\frac{\partial \mathcal{F}}{\partial s}$ is given by:
        
        \begin{equation}
            \frac{ \partial \mathcal{F} }{ \partial s } =    \frac{ \eta_{t} \cdot  \mathcal{D} - \mathcal{N} \cdot (2\eta_{t} - 1) }{\mathcal{D}^{2}}  \beta_{t}  \varsigma ( 1- \varsigma)     
        \end{equation}
        
        \noindent 
        where $\mathcal{N} = \eta_{t} \varsigma$ and $\mathcal{D} = 1 - \eta_{t} + (2 \eta_{t} - 1) \varsigma$ are the numerator and denominator in Eq.~\ref{eq:threshold-proj-filter}, and $\varsigma = \varsigma(\beta_{t} ( s - \eta_{t} + \delta_{\mathrm{tpf}}))$ is the sigmoid term. 
        
    \subsection{Numerical verification} \label{sec:numerical-verification}
    
    The previous subsections have established the volume-constraint mapping, sensitivity transfer strategies and the TPF. These three parts compose the major part of the density-bridged (DB) updating scheme. Two additional techniques should also be introduced to establish this scheme. First, since this method only updates the level-set values in the immediate vicinity of the boundary, periodic reinitialization is necessary to maintain the global level-set property. Second, a $\beta$ schedule is needed, which increases $\beta$ with the iteration count to sharpen the mapping function $\mathcal{H}$ toward a Heaviside function. Both of these are further discussed in section~\ref{sec:solving-framework}.

\begin{figure}[htbp]
        \centering
        \includegraphics[width=0.5\linewidth]{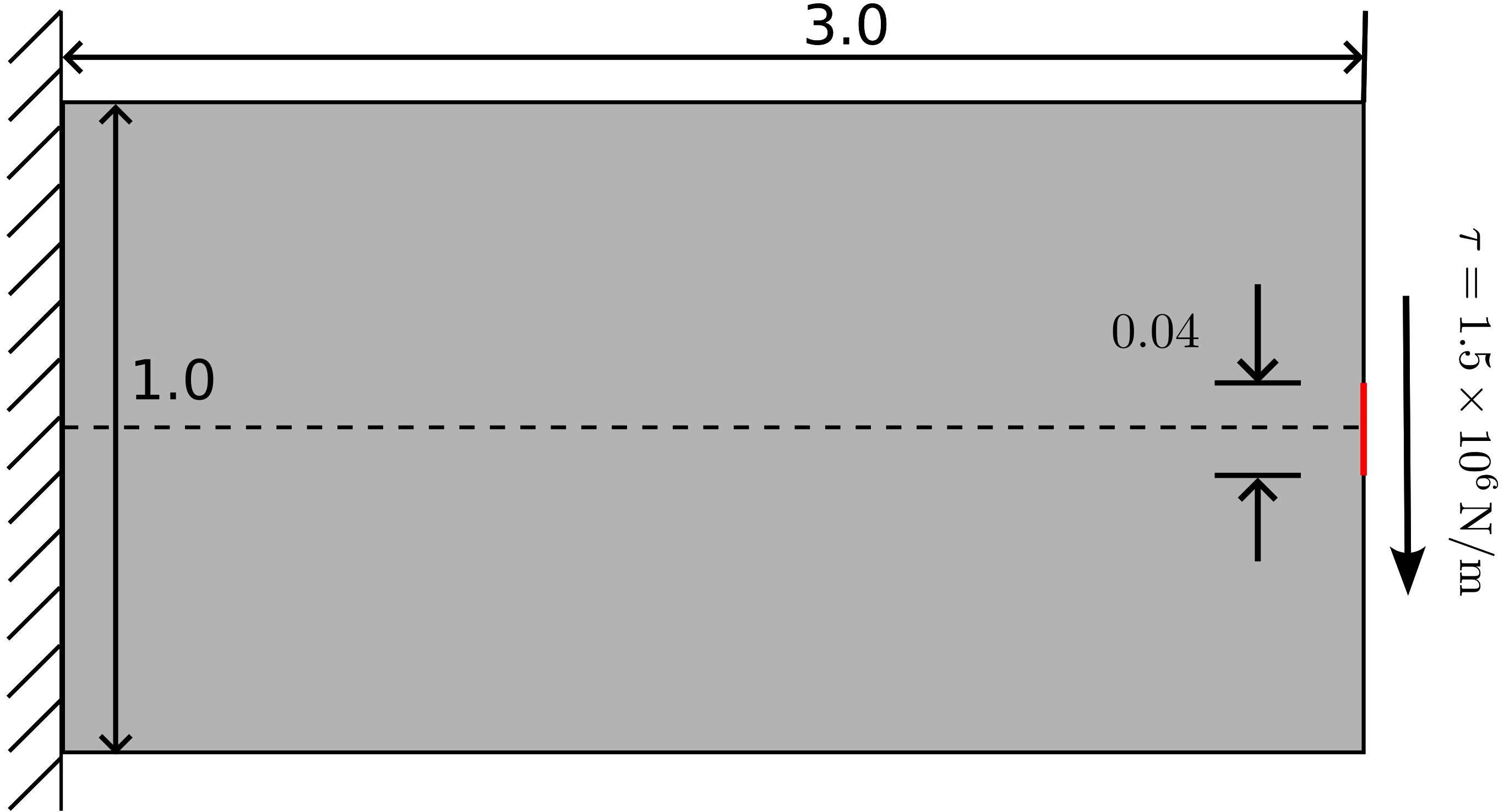}
        \caption{Geometric setup for the cantilever benchmark problem to validate the density-bridged updating scheme, with a mesh discretization of $100 \times 50$}
        \label{fig:cantilever-example-setup}
    \end{figure}

    To demonstrate the validity and efficiency of the density-bridged updating scheme, in this subsection, we update the level set solely via the density scheme and sensitivity transfer with no H-J steps engaged. The optimization is performed on a $2.0 \text{m} \times 1.0 \text{m}$ cantilever beam discretized by a $100 \times 50$ square mesh, as shown in Fig.~\ref{fig:cantilever-example-setup}. The applied traction is $\tau = 1.5\times 10^{6} \mathrm{N/m}$. All methods share the volume fraction $V_{f} = 0.4$. SIMP is initialized from a full gray field, while all other methods use the initial level-set field shown in Fig.~\ref{fig:mapping_illustration}. For the density-bridged cases, we reinitialize the level set every 10 iterations. 
    
    Table~\ref{tab:cantilever-timing-comparison} provides the average per-iteration wall-clock time cost of classical SIMP, the LSM baseline and DB updating schemes\footnote{All timings are compared on a workstation with an Intel Xeon Platinum 8368Q CPU (38 cores, 2.60 GHz base frequency) and 32GB RAM, with all platforms using FEniCSx 0.10}, where the DB scheme is performed using both the OC solver with element-wise sensitivity transfer (OC + elem) and MMA with gradient-based sensitivity transfer (MMA + grad).  Compared with classical LSM, the DB scheme reduces the time cost by $45.3-61.7\%$. The minor overhead compared with SIMP is caused by additional space projection and cheap gradient transfer computation. 
    
    \begin{table}[htbp]
        \centering
        \caption{Average per-iteration wall-clock time (s/iter) for each method. OC + elem: OC solver with element-wise sensitivity transfer; MMA + grad: MMA solver with gradient-based sensitivity transfer.}
        \label{tab:cantilever-timing-comparison}
        \begin{tabular}{lcc}
            \toprule
            \textbf{Method} &  \textbf{Average cost (s/iter)} \\
            \midrule
            SIMP (OC)       & 0.034 \\
            SIMP (MMA)      & 0.090 \\
            DB (OC + elem)  & 0.049 \\
            DB (MMA + grad) & 0.070 \\
            LSM           & 0.128 \\
            \bottomrule
        \end{tabular}
    \end{table}
    
    To quantify the amount of intermediate density over the design domain, the measure of non-discreteness (MND)~\citep{sigmundMorphologybasedBlackWhite2007, wangProjectionMethodsConvergence2011} is used for gray-scale region monitoring. Given the projected density field $\tilde{\rho}$, MND is defined as:  
    
    \begin{equation} \label{eq:mean-none-discreteness}
        \text{MND} = \frac{1}{N_{e}}\sum_{i= 1}^{N_{e}} 4 \tilde{\rho}_{i} (1 - \tilde{\rho}_{i})
    \end{equation}
    
\begin{figure}[htbp]
		\centering
		\subfloat[]{
			\includegraphics[width=0.47\linewidth]{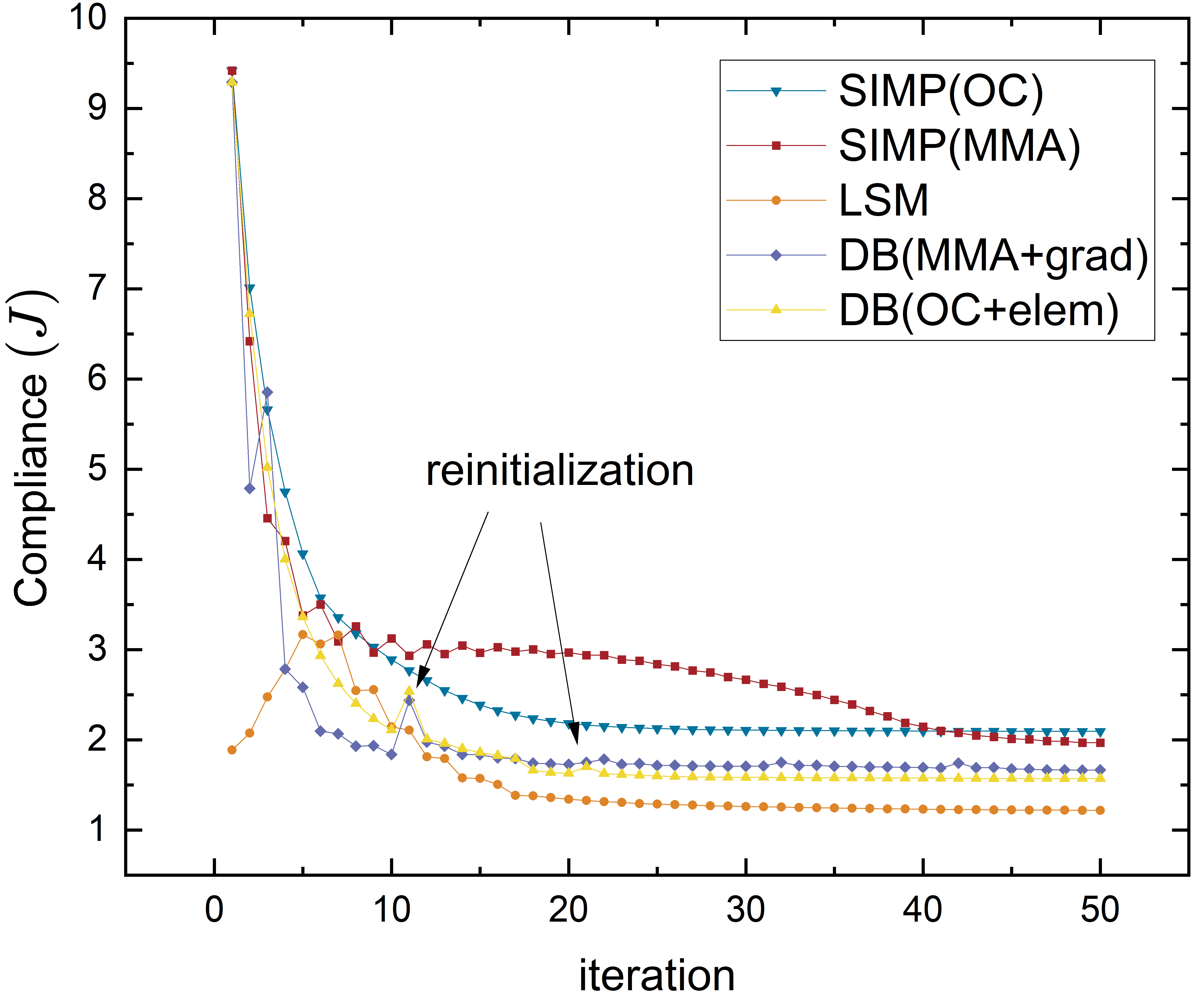}
			\label{fig:cantilever-compliance}
		}
		\subfloat[]{
			\includegraphics[width=0.47\linewidth]{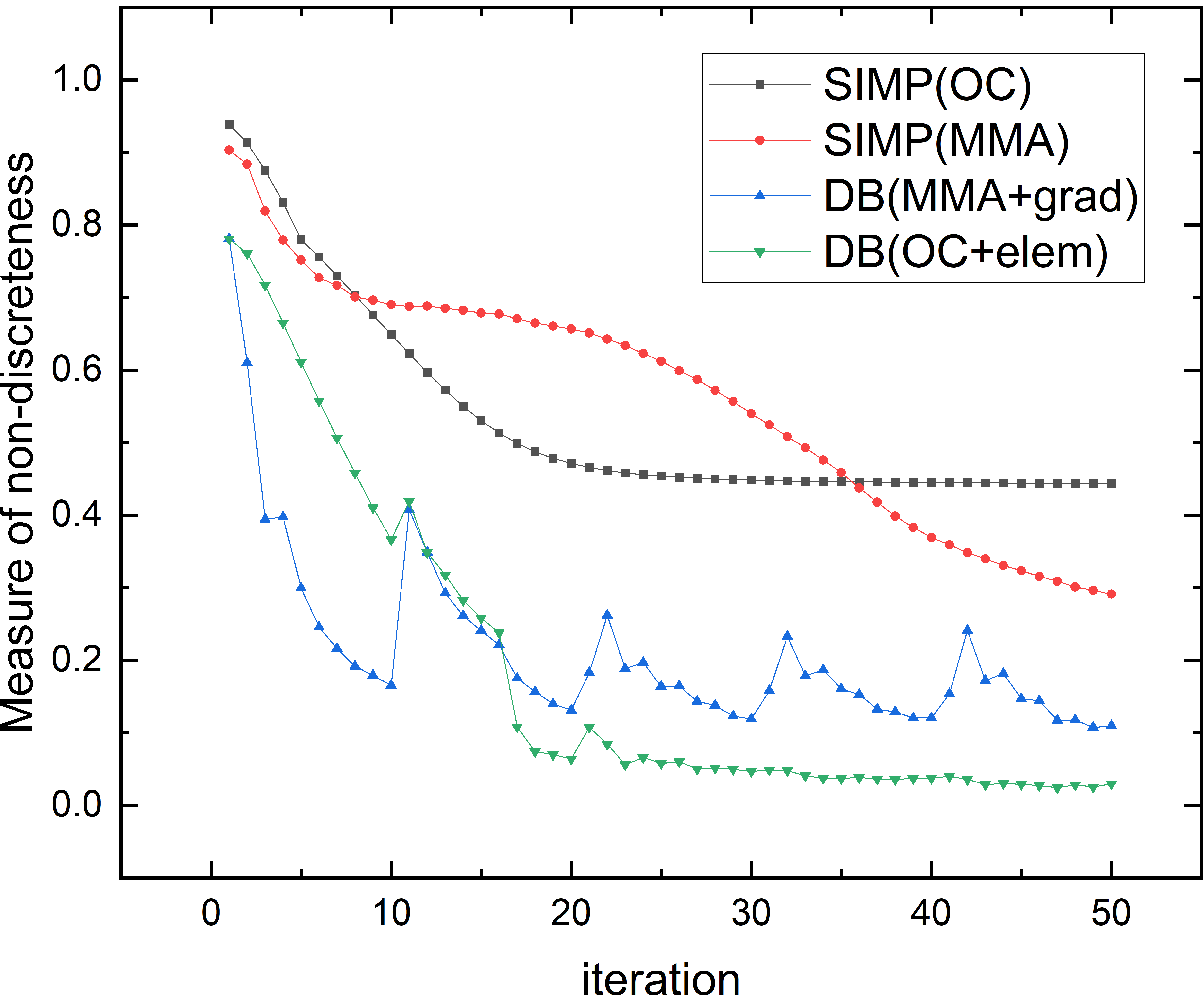}
			\label{fig:cantilever-mnd}
		}
		\caption{Convergence comparison of SIMP (OC and MMA), DB-LSM with OC solver 
			and element-wise sensitivity transfer DB(OC + elem), DB-LSM with MMA solver 
			and gradient-based sensitivity transfer DB(MMA + grad), and classical LSM.
			(a) Compliance history. (b) Measure of non-discreteness.}
		\label{fig:cantilever-iteration-compare}
	\end{figure}

    The convergence history of each method is compared in Fig.~\ref{fig:cantilever-iteration-compare} (a). Classical LSM exhibits an initial compliance increase over the first seven iterations due to material removal before converging and stabilizing at 1.21 J after 20 iterations. SIMP converges at iteration 20 (OC) and 40 (MMA), but yields high final compliance of about 2.0 J. However, from the MND graph, the SIMP method with the MMA solver does not fully converge at iteration 50. Both density-bridged variants show an overall decrease in compliance and reach stable solutions within 25 iterations. MMA + grad converges slightly faster at the beginning than OC + elem. Due to the gray regions, SIMP struggles to converge toward a low MND. In contrast, both DB schemes converge to a lower MND, and MMA + grad exhibits higher final MND than OC + elem, because it updates the level-set value in a relatively larger band. 
	
	\begin{figure}[htbp]
		\centering
		\begin{tabular}{cc} 
			\begin{tabular}{ccc}
				\subfloat[\label{fig:oc-densityonly5}]{%
					\includegraphics[width=0.25\linewidth]{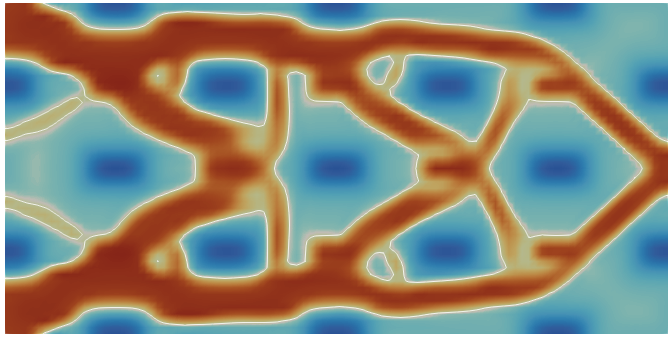}%
				} & 
				\subfloat[\label{fig:oc-densityonly15}]{%
					\includegraphics[width=0.25\linewidth]{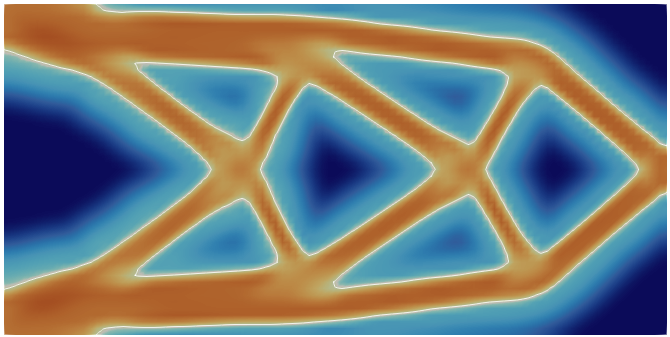}%
				} & 
				\subfloat[\label{fig:oc-densityonly30}]{%
					\includegraphics[width=0.25\linewidth]{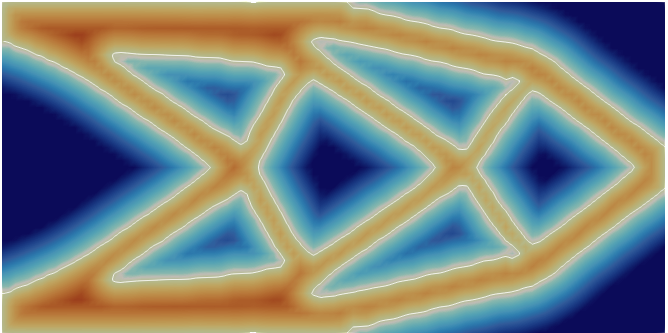}%
				} \\
				
				\subfloat[\label{fig:mma-densityonly5}]{%
					\includegraphics[width=0.25\linewidth]{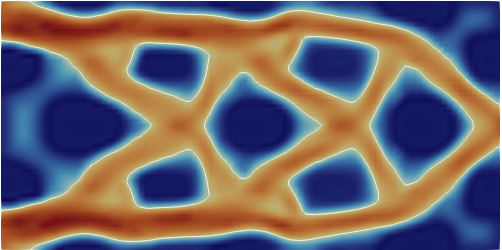}%
				} & 
				\subfloat[\label{fig:mma-densityonly15}]{%
					\includegraphics[width=0.25\linewidth]{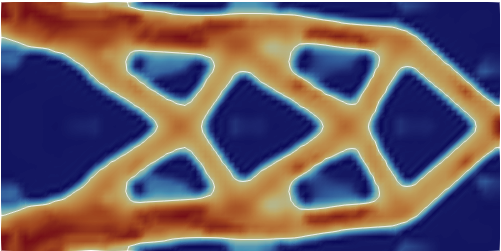}%
				} & 
				\subfloat[\label{fig:mma-densityonly30}]{%
					\includegraphics[width=0.25\linewidth]{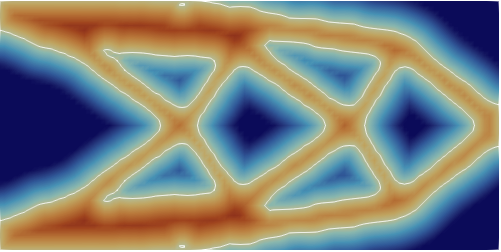}%
				}
			\end{tabular}
			
			\begin{tabular}{c}
				\includegraphics[width=0.08\linewidth]{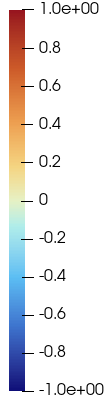}
			\end{tabular}
			
		\end{tabular}
		
		\caption{Optimization results obtained by the DB scheme using the OC solver with element-wise sensitivity transfer (top row, a--c) and the MMA solver with gradient-based sensitivity transfer (bottom row, d--f) at iteration 5 (a, d), 15 (b, e), and 30 (c, f).}
		\label{fig:cantilever-iteration-process}
	\end{figure}
    
    It should be noted that the iteration compliance does not represent the true value due to the difference between the filters applied in each method. To give a fair comparison, we apply the following extraction steps: (1) If the result is an LSF, its density field is extracted by a Heaviside function. (2) The density field is processed through a convolution-type filter with radius $r=1.5$ to avoid discontinuous checkerboard patterns after extraction. (3) A projection filter with $\beta_{p} = 10$ is applied to the density field for LSM and SIMP since the volume threshold is 0.5, while a TPF with $\beta_{t} = 20$ is used for DB-LSM. This $\beta_{t}$ is adjusted for the same steepness. (4) The compliance is computed using Eq.~\ref{eq:simp-optim} with $p=3.5$. 
    
    Compliance values computed on the extracted density fields are summarized in Table~\ref{tab:cantilever-extracted_compliance}. Among all the results, the DB scheme produces the lowest compliance, even without the H-J stage of the full DB-LSM framework. 
    
    \begin{table}[htbp]
    	\centering
    	\caption{Compliance values of different methods evaluated on the extracted geometries}
    	\label{tab:cantilever-extracted_compliance}
    	\begin{tabular}{lcccccc}
    		\toprule
    		& \makecell{SIMP \\ (OC)} 
    		& \makecell{SIMP \\ (MMA)} 
    		& \makecell{LSM} 
    		& \makecell{DB \\ (OC + elem)} 
    		& \makecell{DB \\ (MMA + grad)} \\
    		\midrule
    		Iteration Compliance (J)  & 2.0930 & 1.9669 & 1.2165 & 1.5708 & 1.6659 \\
    		Extracted Compliance (J)  & 1.3748 & 1.2031 & 1.2670 & 1.1513 & 1.0979 \\
    		\bottomrule
    	\end{tabular}
    \end{table}
    
    
    The evolution of the level-set field $\phi$ during the DB scheme is shown in Fig.~\ref{fig:cantilever-iteration-process}, for OC + elem and MMA + grad, respectively. Both schemes converged to structurally similar results at iteration 30, producing crisp boundaries with small gray regions. Minor saw-tooth artifacts remain along some boundaries and at corners, which is expected since the gradient on each element is not smooth enough. In the full DB-LSM framework, these artifacts can be eliminated by the subsequent LSM stage, which is further discussed in section~\ref{sec:solving-framework}. 
    
	\section{Adaptive optimization framework}\label{sec:solving-framework}

    
    \subsection{Stage control and steepness scheduling} \label{sec:stage-and-scheduling}
    
    \subsubsection{Three-stage solving process} \label{sec:stage-settings}
    
    In section~\ref{sec:density-bridged-level-set}, we presented the DB level-set updating scheme, which produces coupled, consistent density and level-set fields that evolve simultaneously. Because both schemes share a consistent objective, the framework naturally allows seamless switching between the density-bridged and H-J updating schemes. By incorporating stage transitions, steepness scheduling, plateau detection and automatic hole nucleation, this framework produces clean structures with smooth boundaries. It also has the ability to generate high-quality structures across a range of iteration budgets without requiring explicit convergence, which is discussed in section~\ref{sec:numerical-examples}.
    
    We adopt a three-stage strategy to balance the topological evolution and the boundary refinement: (1) a density-bridged updating stage for better global search and exploration, (2) an adaptive stage that can switch between both methods to accelerate convergence, and (3) a final H-J stage to ensure boundary smoothness and high-fidelity structures. 
    
    A typical selection of 35\%, 35\% and 30\% for stages 1, 2 and 3, respectively, is often applicable for most cases, but the second stage is optional and all stage proportions are fully flexible.
    
    \subsubsection{Level-set reinitialization} \label{sec:reinit-control}
    
    
    Similar to the classical LSM, DB-LSM lacks the inherent capability to update the LSF far from the interface. Specifically, this framework relies on a tailored reinitialization strategy to maintain the gray region near the boundaries. By doing so, it not only preserves the property of the LSF, but also prevents optimization solvers from stalling on flat plateaus and accelerates the overall convergence.
    
    
    The reinitialization frequency depends on the active updating scheme. Under the density-bridged scheme, periodic reinitialization every 5--10 iterations is always required, while for the H-J updating scheme, it is applied every 1--3 iterations to keep the LSF up to date. Additionally, reinitialization is always performed when the two schemes are compared and switched. 
    
    
    It should be noted that reinitialization typically introduces an increase in the structural compliance, mainly due to the expansion of the gray region near the structural boundaries. Although compliance sometimes increases substantially after reinitialization, the structural boundary is preserved and the newly created gray region can be updated in subsequent steps. In addition, the mapping function $\mathcal{H}$ and the TPF $\mathcal{F}$ collectively work as band-pass filters that confine the density transition to a narrow region near the interface, and perturbations to the LSF far from the zero-level set are suppressed. Consequently, such compliance increment remains bounded and is typically reduced rapidly right after reinitialization, ensuring that convergence stability is not compromised. 
    
    \subsubsection{Steepness scheduling} \label{sec:steepness-scheduling}
    
    As discussed in section~\ref{sec:sensitivity-analysis}, structural compliance is evaluated by the mapped density field. At fixed $\alpha$, the mapping approaches $\alpha H(\phi)$ for $\phi \neq 0$ as $\beta$ increases, and the gray transition band narrows.
    
    To preserve a robust global search with controlled boundary refinement, the steepness parameter should be held constant until the primary topology is established. A practical starting point is $\beta_{0} \in [8, 10]$, and it is gradually increased to a final value of 100 to 150. In the proposed three-stage framework, such an update is performed during the second stage to sharpen the structural boundaries, i.e., $\beta$ is increased between 30--35\% and 70\% of the iterations, and it is held during the H-J stage. In the numerical cases given in section~\ref{sec:numerical-verification}, we can control the steepness using the same method and proportion without switching stages. It is worth noting that increasing it too early can prematurely diminish the gray transition band, thereby impeding topology evolution and potentially compromising the stability of the convergence process.  
    
    
    \subsection{Boundary smoothing and regularization}
    
    To achieve smooth boundaries, the DB-LSM framework relies on an H-J updating stage for refinement. However, classical H-J evolution alone is typically insufficient to maintain interface smoothness. Therefore, additional filtering and smoothing techniques are essential for the H-J update scheme. A sensitivity filter of the same form as Eq.~\ref{eq:convolutional-type-filter}, omitting the volume weights $v_{i}$, is applied to the shape sensitivity density $\beta_{J}$ near interfaces to suppress spurious oscillations and keep boundaries smooth. Two additional regularization techniques are further incorporated, given as follows: 
    
    The first is the Hilbertian velocity extension proposed by~\citet{degournayVelocityExtensionLevelset2006}. It has been shown to substantially speed up convergence and improve the boundary quality of classical LSM. Such extension can be described as finding $\overline{\boldsymbol{V}} \in H^{1} (D)$ such that:
    
    \begin{equation}
         \int_{D} (a \nabla \overline{\boldsymbol{V}} \cdot \nabla \boldsymbol{X} + \overline{\boldsymbol{V}} \boldsymbol{X}) d\Omega = - \int_{D} (\beta_{J} + \Lambda_{V} ) \delta(\phi) \boldsymbol{X}  d\Omega \qquad \forall  \boldsymbol{X} \in H^{1} (D)
    \end{equation}
    
    \noindent 
    where $a = h_{\min}^{2}$ is a regularization parameter scaled to the minimum mesh size, and $\delta(\phi)$ is a smoothed Dirac delta function. $\beta_{J}$ and $\Lambda_{V}$ are defined in section~\ref{sec:theoretical-background}. The normalized velocity $\boldsymbol{V}^{*}$ is then used in Eq.~\ref{eq:hamilton-jacobi} to evolve the LSF, computed by: 
    
    \begin{equation}
        \boldsymbol{V}^{*} = \frac{\overline{\boldsymbol{V}} }{\|\overline{\boldsymbol{V}}\|_{H^{1}}}
    \end{equation}
    
    Then $\boldsymbol{V}^{*}$ is substituted for the scalar normal speed $\boldsymbol{V}_{n}$ in Eq.~\ref{eq:hamilton-jacobi} to update the level set. $||\cdot||_{H^{1}}$ is induced by the inner product in $H^{1} (D)$, defined as:  
    
    \begin{equation}
        (\boldsymbol{u}, \boldsymbol{w})_{H^{1}} = \int_{D} (a \nabla \boldsymbol{u} \cdot  \nabla \boldsymbol{w} + \boldsymbol{u} \boldsymbol{w}) dx
    \end{equation}
    
    The second is an Allen-Cahn (AC) filter~\citep{allenMicroscopicTheoryAntiphase1979, chenRegularizedLatticeBoltzmann2025}. By applying a reaction-diffusion equation after evolution, it sharpens the LSF by driving $\phi$ toward $\pm 1$ while simultaneously diffusing features below the regularization length $\alpha_{AC} h_{\min}$, thus eliminating spurious small holes and isolated islands, defined by:    
    
    \begin{equation}
        \begin{cases}
            \frac{ \partial \phi }{ \partial t } = \backepsilon^{2} \nabla^{2} \phi  - f (\phi )  \qquad  (x,t) \in D \times (0, T] \\
            \phi (x,0) = \phi_{0} (x)
        \end{cases}
    \end{equation}
    
    \noindent
    where $T$ is the total solution time, $\backepsilon = \alpha_{AC} h_{\min}$ is the interface regularization length, with $\alpha_{AC}$ a scaling factor typically in the range $[0.5, 2.0]$. $f(\phi) = \phi^{3} - \phi$ is the derivative of the double-well function $W(\phi) = \frac{1}{4} (1 - \phi^{2})^{2}$, driving the LSF $\phi$ towards $\pm 1$; $\phi_{0}$ is the LSF in the current iteration. To preserve the gray-band region in exploration, the level-set regularization is only active in H-J schemes. 
    
    \subsection{Switching criteria and convergence monitoring} \label{sec:switching-criteria-and-converge-monitor}
    
    \subsubsection{Adaptive switching metrics} \label{sec:switch-metrics}
    As noted in section~\ref{sec:numerical-verification}, the DB-LSM framework computes target compliance on the mapped density field, which is consistent across both density-based and level-set representations. Consequently, a core advantage of the DB-LSM framework is its ability to dynamically switch between density-based and level-set update schemes. To further control such switching, it is beneficial to monitor the variation of results and take adaptive optimization steps accordingly.
    
    To select between competing updating schemes during the iterative process, we introduce an objective improvement asymmetry (OIA) metric, which measures the relative objective decrease from two candidate updates:
    
    \begin{definition}[Objective Improvement Asymmetry]
        For two update schemes $i$ and $j$, the OIA at iteration $k$ is defined as
        \begin{equation}
            \text{OIA}_{k}(i, j) =
            \begin{cases}
                0, & \Delta J_{k}^{(i)}=\Delta J_{k}^{(j)}=0, \\
                \dfrac{\Delta J_{k}^{(i)}-\Delta J_{k}^{(j)}}
                {\max\!\left(\left|\Delta J_{k}^{(i)}\right|,\left|\Delta J_{k}^{(j)}\right|\right)},
                & \text{otherwise}.
            \end{cases}
        \end{equation}
    \end{definition}
    
    In this work, we compare the OIA of density-bridged (DB) and H-J updates $\text{OIA}(\mathrm{DB}, \mathrm{H\text{-}J})$ via a trial step, and simply switch from DB to H-J update when $\text{OIA}_{k}(\mathrm{DB}, \mathrm{H\text{-}J}) < -\epsilon$ and vice versa. 
    
    \subsubsection{Plateau detector} \label{sec:plateau-detector}
    
    In practical applications, the iteration may stagnate at some suboptimal intermediate structures where the change of objective becomes negligible over many consecutive iterations. Such behavior can be identified by a normalized variance measure, defined as: 
    
    \begin{equation}\label{eq:normalized-improvement}
        s_{J} = \frac{J_{k-1} - J_{k}}{\max \left(\left| J_{k-1 } \right|, \epsilon \right)}
    \end{equation}
    
    Over a sliding window of length $L$, let $\mu_{J}^{(L)}$ be the mean of $|s_J|$ and let $\text{CV}^{(L)}$ be the coefficient of variation of the objective values $J$ in that window, computed as $\operatorname{std}_L(J)/\max(|\operatorname{mean}_L(J)|,\epsilon)$. Stagnation is declared when both quantities satisfy the prescribed thresholds:
    
    \begin{equation}
        \mu_{J}^{(L)} \leq \hat{\mu} \qquad  \text{CV}^{(L)} < \widehat{\text{CV}}    
    \end{equation}
    
    The introduction of such a plateau detector enables the framework to trigger the scheme comparison once a stagnation point is reached, thus serving as a plateau-escape mechanism. Early stopping can additionally be incorporated by counting consecutive plateaus. 
 
    \subsection{Hole nucleation}
    
    As discussed in section~\ref{sec:density-bridged-level-set}, we suppress interior variations using the boundary factor $\mathcal{B}$ to ensure the stability of element-based transfer, which causes it to fail to initiate holes away from the boundaries. To address this limitation, we introduce an explicit hole nucleation algorithm based on the topological derivative~\citep{burgerIncorporatingTopologicalDerivatives2004, IntroductionTopologicalDerivative2021}.   
    
    To identify favorable locations for hole nucleation, we employ the topological derivative of the objective function $\mathcal{J}$. It measures the first-order variation induced by introducing a small cavity $z + \zeta \omega$, defined as:
    
    \begin{equation} \label{eq:topological-derivative}
        \mathrm{d}_{\mathscr{T}} \mathcal{J}(\Omega_{0}, \omega, z) = \lim_{\zeta \rightarrow 0} \frac{\mathcal{J} (\Omega_{0} \backslash \overline{z + \zeta \omega }) -\mathcal{J} (\Omega_{0})}{\mathscr{P} (\zeta)} 
    \end{equation}

    \noindent 
    where $\omega$ denotes a unit cavity (typically a disk or sphere). $\mathscr{P}(\zeta) = \zeta^{d}|\omega|$ is the measure of the scaled inclusion in $d$-dimensional space. 
       
    To account for the prescribed geometric solid fraction in the hole-nucleation criterion, we use the Lagrangian:
        
    \begin{equation}
        \mathcal{L}(\Omega) = \mathcal{J}(\Omega) + \Lambda\left(|\Omega|-V_f|D|\right)
    \end{equation}
    
    \noindent 
    where $\Lambda$ is the Lagrange multiplier associated with the prescribed volume fraction $V_{f}$, with a practical choice $\Lambda = \Lambda_{OC}$. 
    
    Nucleation at location $z$ is considered beneficial if it decreases the Lagrangian, 
    
    \begin{equation}
    \mathrm{d}_{\mathscr{T}} \mathcal{L} (\Omega, \omega, z ) = \mathrm{d}_{\mathscr{T}}  \mathcal{J} (\Omega, \omega , z) -  \partial_{\mathscr{T}} |\Omega| \cdot \Lambda < 0 
    \end{equation}
    
    \noindent
    Here, \(\partial_{\mathscr T}|\Omega|\) denotes the volume removed divided by \(\mathscr P(\zeta)\), which equals one for an interior cavity. For the discretized problem, this condition can be expressed in terms of element-wise sensitivities. In the case of compliance minimization, the topology derivative can be related to density sensitivity, leading to the following nucleation indicator: 
    
    \begin{equation}
        \mathscr{F}_{e} =  - \mathcal{K} \frac{\rho}{p v_{e}}\frac{ \partial J }{ \partial \rho_{e} } -  \partial_{\mathscr{T}} |\Omega| \cdot \Lambda
    \end{equation}
    where $\mathcal{K} \geq 1$ is a scaling constant. Elements satisfying $\mathscr{F} < 0$ are identified as candidates for hole nucleation. 
    
    Although the criterion $\mathscr{F}_{e} < 0$ provides a theoretical indicator for nucleation, its direct application can cause aggressive material removal when sensitivity is flat. To keep nucleation controllable, candidates are restricted to interior solid elements satisfying $\phi_{e} > \phi_{\lim}$, where $\phi_{\lim}$ is close to 1, and holes are nucleated only on a small fraction (typically 2\% to 5\%) with the most negative $\mathscr{F}_{e}$. Those elements are then assigned a prescribed negative level-set value $\phi_{e} \leftarrow -\phi_{c}$ to initiate hole nucleation, where $\phi_{c}$ is a prescribed constant.
    
    
    \begin{figure}[htbp]
    	\centering
    	\includegraphics[width=1.0\linewidth]{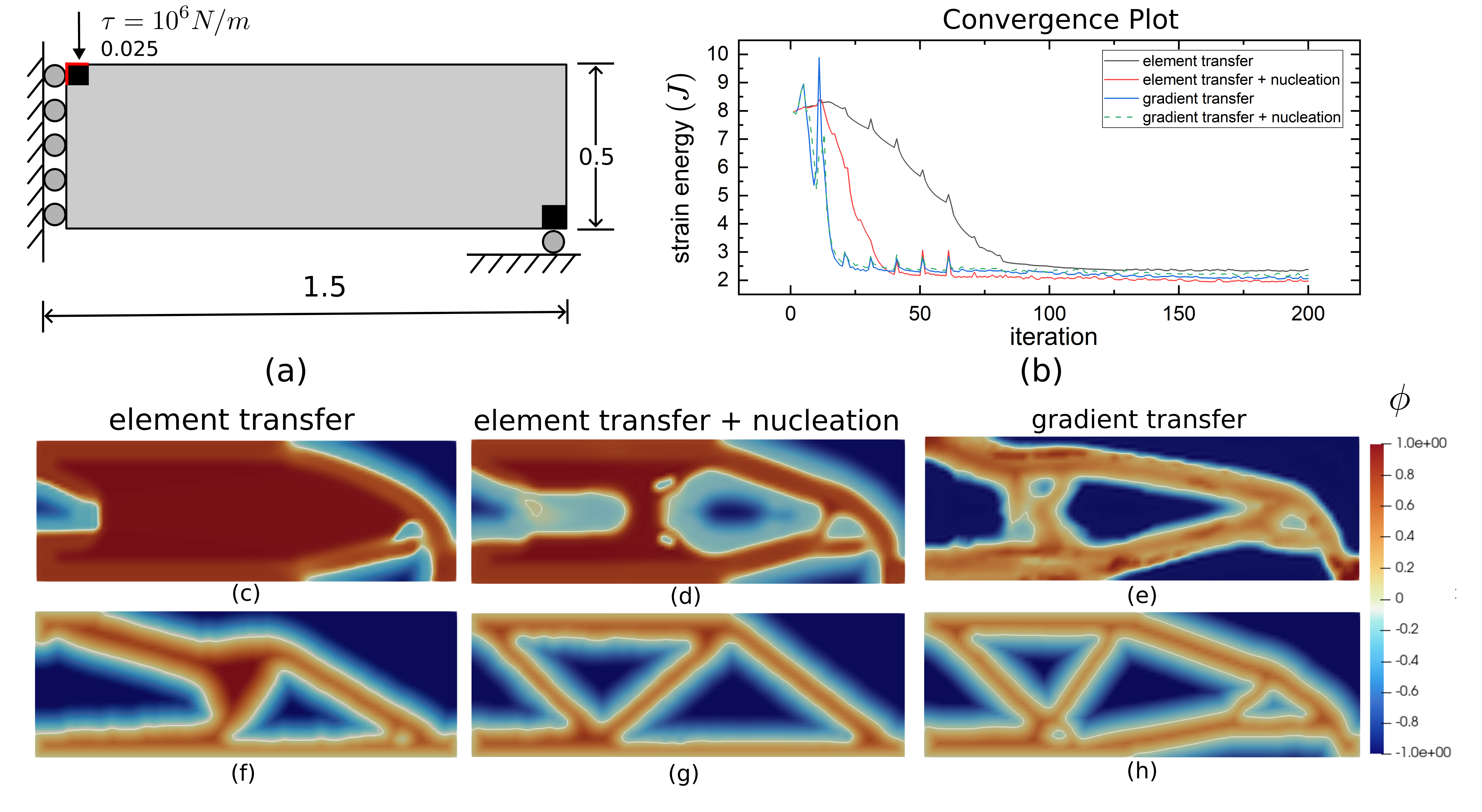}
    	\caption{Level-set field $\phi$ at iteration 25 (top row) and iteration 200 (bottom row): (a) geometry and load of a $1.5 \mathrm{m}\times 0.5 \mathrm{m}$ MBB beam structure with $120 \times 40$ mesh discretization, starting from a full-solid initial condition; (b) convergence plot of different methods; (c)(f) element transfer without nucleation; (d)(g) element transfer with nucleation; (e)(h) gradient transfer without nucleation. The result of gradient-based sensitivity transfer with nucleation is not shown separately}
    	\label{fig:compareholegen}
    \end{figure}
    
    The proposed nucleation strategy is validated on the MBB beam initialized from a full solid for both sensitivity transfer mechanisms. Fig.~\ref{fig:compareholegen} compares the level-set field at iterations 25 and 200 for different methods. As shown in the convergence plot (Fig.~\ref{fig:compareholegen}(b)), for element-based sensitivity transfer, the introduction of the explicit nucleation strategy significantly accelerates convergence. Meanwhile, at iteration 25 of element-wise transfer, a small hole was formed near the boundary (Fig.~\ref{fig:compareholegen}(c)), reflecting that element-based transfer only has hole generation ability near boundaries, leading to insufficient topological changes in the interior domain (Fig.~\ref{fig:compareholegen}(f)). By adding the nucleation strategy, DB-LSM generates holes in the interior of the geometry (Fig.~\ref{fig:compareholegen}(d)), and nucleation also improves the quality of the final structure (Fig.~\ref{fig:compareholegen}(g)). 
    
    In contrast, the gradient-based transfer inherently preserves the ability to generate holes without explicit intervention. Once the gradient clipping is correctly applied, new cavities can emerge naturally during the optimization process (Fig.~\ref{fig:compareholegen}(e)). Additional hole nucleation is not helpful and may slow down convergence or even deteriorate the results.
    
    It should be noted that an initial condition of $\phi \equiv 0$ maps the entire domain to a constant density $V_{f}$. This can make the DB scheme behave analogously to standard SIMP at first. Because every point lies on the zero-level set, high $\mathcal{B}$ everywhere enables global hole nucleation. This initialization remains viable in the MBB example. Whether this behavior translates to general cases with complex geometries and loading conditions warrants further investigation. 
    
    \subsection{Full optimization framework}
    
    \begin{figure}[htbp]
        \centering
        \includegraphics[width=0.8\linewidth]{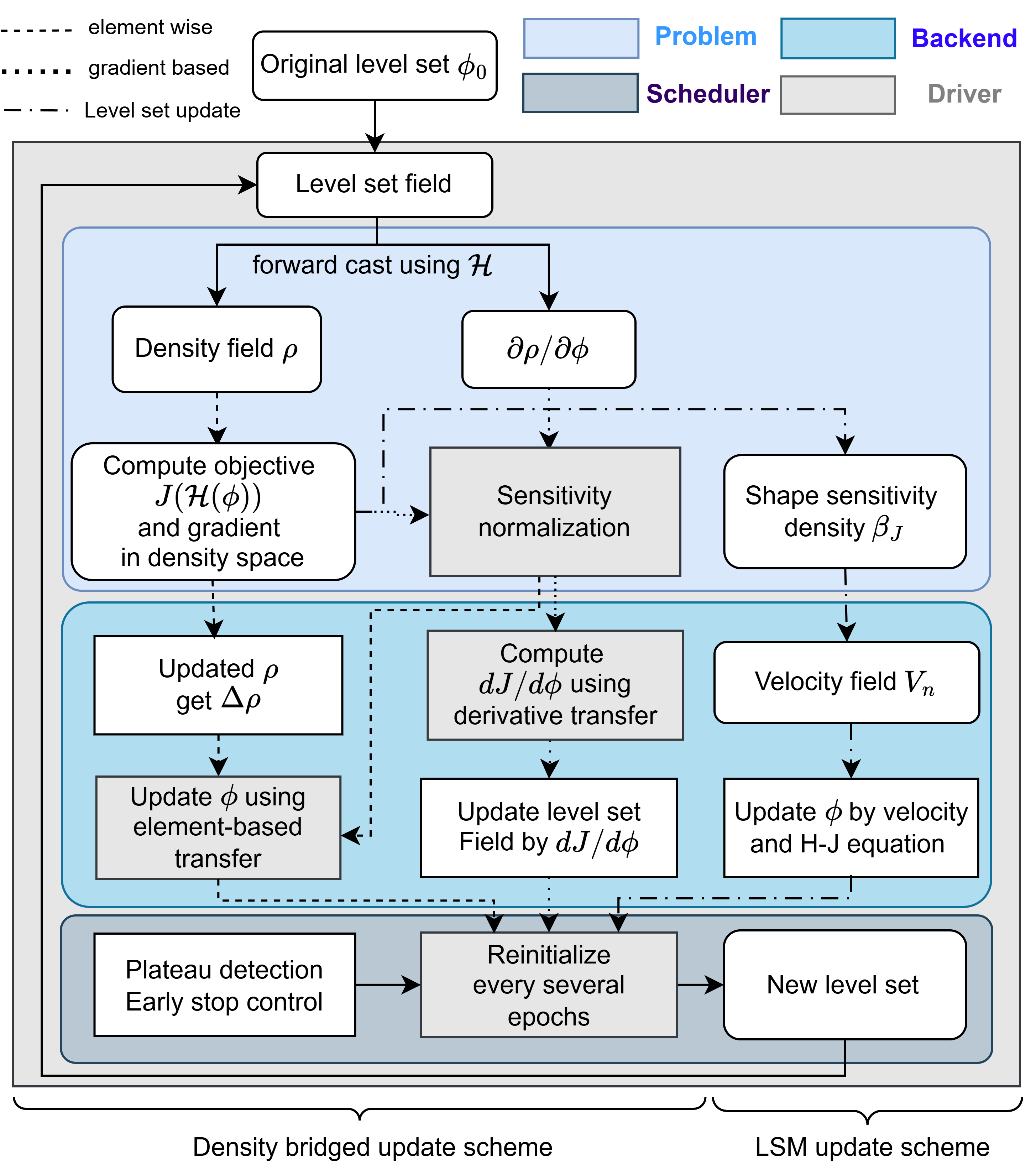}
        \caption{Full code implementation architecture of the density-bridged level-set framework, illustrating the element-transfer (dashed), gradient transfer (dotted), and LSM-based update schemes (dash-dot).}
        \label{fig:fullprogramstructure}
    \end{figure}
    
    The code of this framework is implemented in FEniCSx~\citep{barattaDOLFINxNextGeneration2023}. The program is organized into several modules, and the overall code architecture is illustrated in Fig.~\ref{fig:fullprogramstructure}.  This framework allows the level-set update scheme to switch between the DB scheme and classical H-J advection. It consists of four major components, listed as follows: 
    
    \begin{enumerate}[1.]
        \item \texttt{Problem} defines the finite element problem and physical constraints. It provides a \texttt{forward\_cast} method to map the level-set field $\phi$ via $\mathcal{H}(\phi)$. It also computes the objective gradient $\frac{\partial J}{\partial \rho}$ and $\beta_{J}$ required for the updates. 
        
        \item \texttt{Backend} performs updates within its respective optimization space. The sensitivity transfer method depends on the backend, as discussed in section~\ref{sec:optim-solvers}; the backend then updates $\phi$ together with \texttt{Driver} through one of the three schemes.  
        
        \item \texttt{Scheduler} governs the progression of optimization. It manages stage transitions and the continuation steepness schedule, detects plateaus, and issues reinitialization and early stopping signals to the \texttt{Driver}.
        
        \item \texttt{Driver} serves as the central coordinator. It receives signals from the \texttt{Scheduler}, compares candidate schemes,  and selects the active \texttt{Backend} for the current stage. It also manages data transfer between components and performs auxiliary computations, such as sensitivity transfer and normalization.
    \end{enumerate} 
    
	\section{Numerical Examples}\label{sec:numerical-examples}
    
    In the following numerical examples, the results of the DB-LSM framework are compared against classical SIMP, LSM and the ordinary differential equation-driven level-set density method (ODE-LSD) proposed by~\citet{liuODEdrivenLevelsetDensity2021a}, which is a recent competitive hybrid approach that preserves smooth boundaries while maintaining SIMP-like effectiveness. The material for analysis is modeled as standard steel with a Young's modulus $E = 210 \text{GPa}$, Poisson's ratio $\nu = 0.3$, and density $\rho = 7890 \text{kg}/\text{m}^{3}$. The L-bracket and 2D lattice connection examples are computed using the OC solver with element-wise sensitivity transfer, while all 3D cases are obtained by the MMA solver with gradient-based sensitivity transfer. The SIMP examples are all initialized from a full gray scale with the design region starting from the density value $V_{f}$, and ODE-LSD is initialized from a full solid state with $\phi = 0.1$. 
    
    \subsection{L-bracket}  
    
\begin{figure}[htbp]
		\centering
		\includegraphics[width=0.4\linewidth]{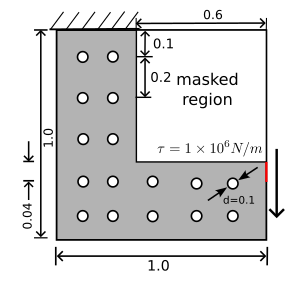}
		\caption{Geometry configuration of the L-bracket example}
		\label{fig:lbeamexample}
	\end{figure}

    The L-bracket structure is a canonical benchmark with which the classical SIMP method often struggles. The optimization is carried out on a $1.0 \text{m} \times 1.0 \text{m}$ square domain, where the top-right $0.6 \text{m} \times 0.6 \text{m}$ region is excluded via a zero-density mask. The mesh is set to $100 \times 100$ elements. Circular holes with diameter $0.1 \text{m}$ are uniformly distributed as the initial level-set configuration, as shown in Fig.~\ref{fig:lbeamexample}. The prescribed volume fraction is $V_{f} =0.4$, and a downward traction $\tau = 1 \times 10^{6} \text{N/m}$ is applied over a segment of length $0.04 \text{m}$ at the tip of the lower arm. The density-filter radius is set to $r=3.0 \times h_{\min}$. The iteration number is generally set to 50, but due to the slow convergence of classical LSM, the iteration number for LSM is set to 200. 
    
\begin{figure}[htbp]
    	\centering
    	\includegraphics[width=0.8\linewidth]{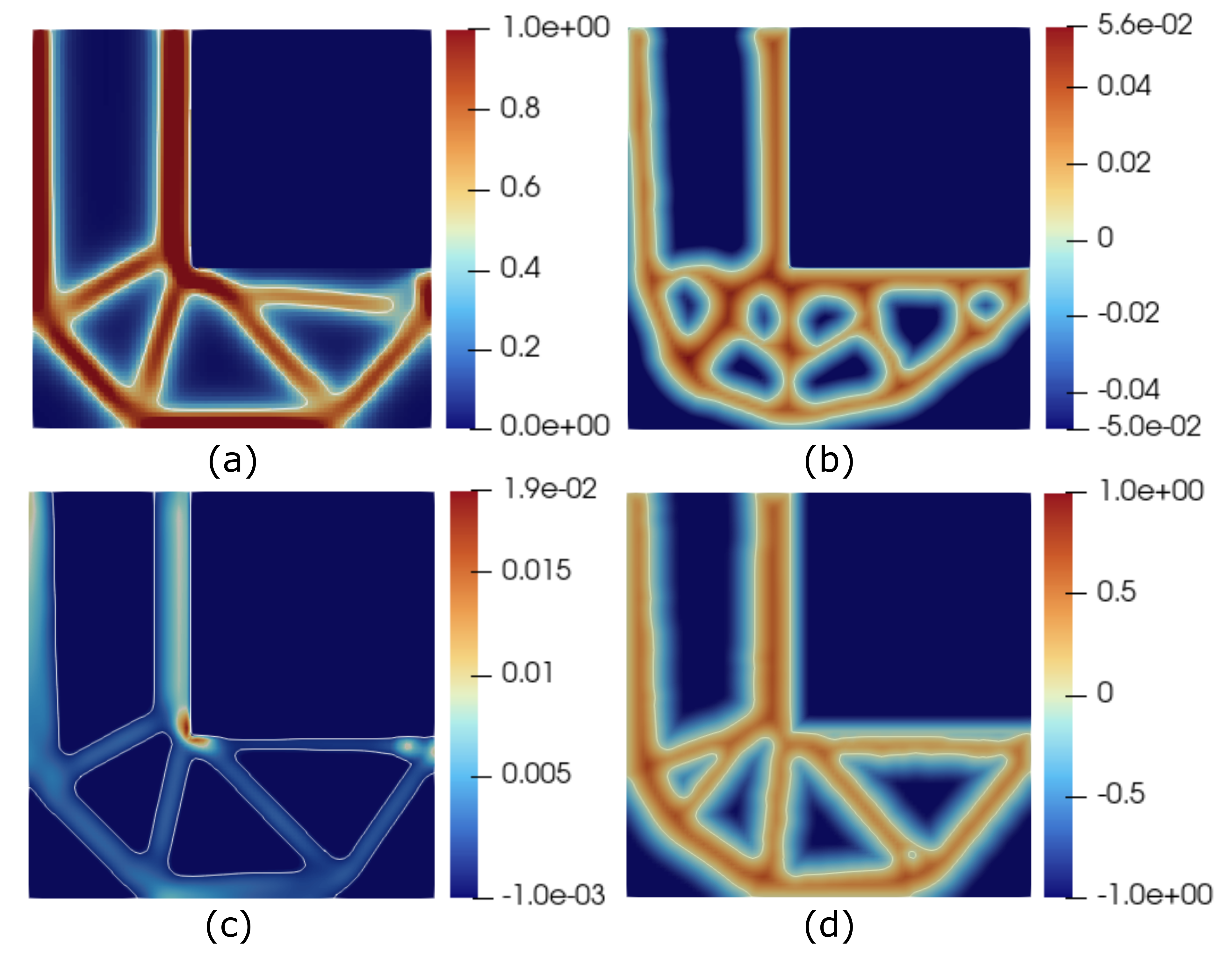}
    	\caption{Converged density field obtained by SIMP (a), and level-set fields obtained by classical LSM (b), ODE-LSD (c), and DB-LSM (d)} 
    	\label{fig:lbracketcompare}
    \end{figure}

    The structures obtained by different methods are listed in Fig.~\ref{fig:lbracketcompare}. As the results show, SIMP formed the major load-bearing structure, but a blurred intermediate-density region still remained near the sharp re-entrant corner, leading to gray-scale artifacts near the bracket tip and yielding a broken connection at the end of the bracket after extraction by a threshold $\rho = 0.5$. Classical LSM converged to a suboptimal structure without a clear support truss. ODE-LSD and DB-LSM both yield clear supporting structures with crisp boundaries. 
    
    We note that the feature size can be roughly controlled by the radius $r$ of the density filter discussed in section~\ref{sec:threshold-projection-filter}. A larger $r$ typically suppresses fine features and promotes gray-scale regions, which can degrade the solution quality. To give a comprehensive comparison, another typical value $r = 1.5\times h_{\min}$ is chosen to assess the sensitivity to regularization strength. As shown in Table~\ref{tab:L-bracket-compliance-table},  DB-LSM yields the lowest compliance across both filter radii, about $5\%$ lower than ODE-LSD. Moreover, when $r$ increases from $1.5$ to $3.0 \times h_{\min}$, SIMP suffers from a major structural break due to the gray region near the tip, while ODE-LSD and DB-LSM both show small performance degradation, demonstrating that DB-LSM is more robust to filter regularization compared with SIMP. 
    
    \begin{table}[h]
        \begin{tabular}{lcc}
            \toprule
            Method & Iteration & Compliance \\
            \midrule 
            SIMP ($r=3.0 \times h_{\min}$) & 50 &  1.9081 \\ 
            SIMP ($r=1.5 \times h_{\min}$) & 50 &  1.4825 \\ 
            LSM  & 200  &  1.5693 \\ 
            ODE-LSD ($r=3.0 \times h_{\min}$) & 50 & 1.4327 \\
            ODE-LSD ($r=1.5 \times h_{\min}$)  & 50 & 1.3944 \\
            DB-LSM ($r=3.0 \times h_{\min}$) & 50 & 1.3343 \\
            DB-LSM ($r=1.5 \times h_{\min}$) & 50 & 1.3090 \\ 
            \bottomrule 
        \end{tabular}
        \caption{Extracted final converged compliance of SIMP, LSM, ODE-LSD and DB-LSM. The iteration number for LSM is 200 to ensure convergence.}
        \label{tab:L-bracket-compliance-table}
    \end{table}
    
\begin{figure}[htbp]
    	\centering
    	\includegraphics[width=0.95\linewidth]{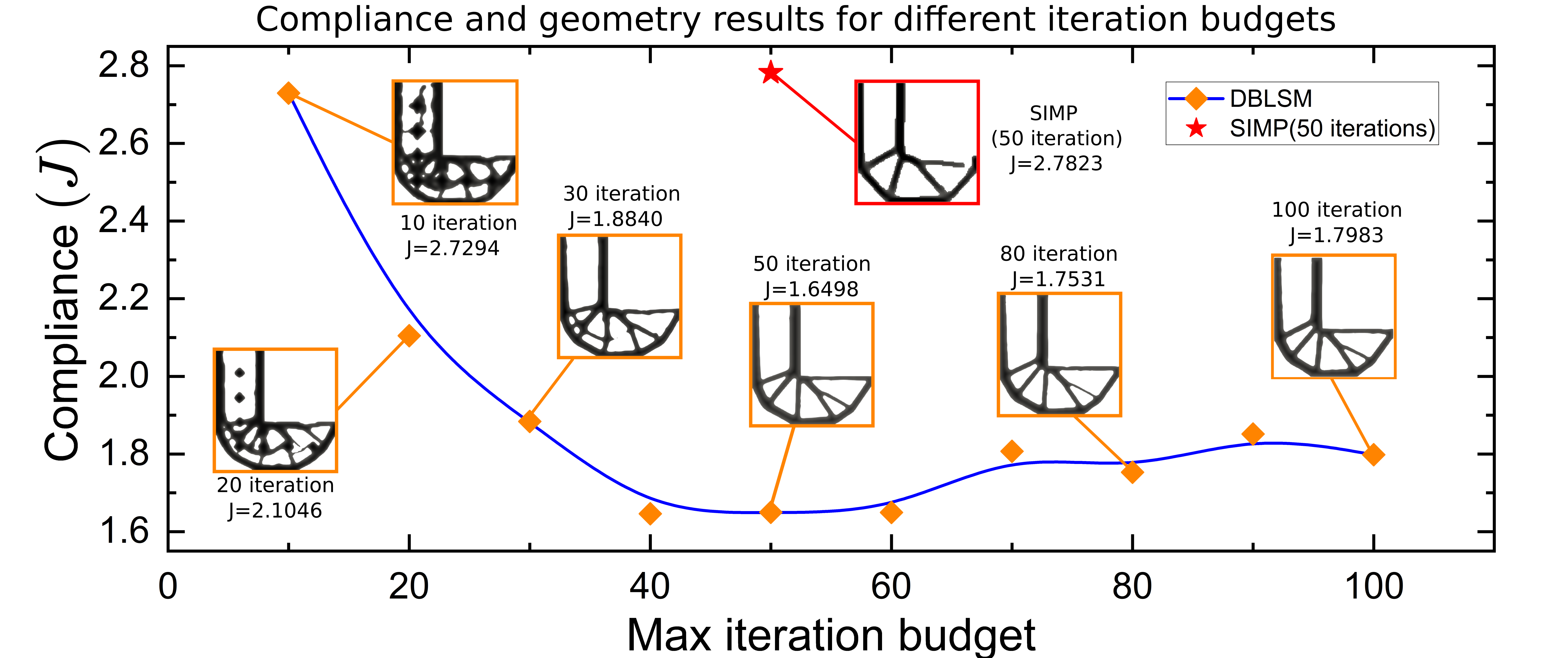}
    	\caption{Geometric structures and compliance results achieved using the DB-LSM framework under different iteration budgets, with the result of SIMP marked for reference}
    	\label{fig:lbracketbudgetcompare}
    \end{figure}

    
    Fig.~\ref{fig:lbracketbudgetcompare} compares the compliance and optimized topologies obtained under different iteration budgets with filter radius $r = 1.5 \times h_{\min}$. In contrast to the broken structure of SIMP, the DB-LSM framework consistently yields smooth, well-defined boundaries, producing a clean load path near the re-entrant corner. Even at iteration budget 30, DB-LSM yields a smooth intermediate structure without gray regions or broken structures, demonstrating an essential feature of the DB-LSM framework: smooth boundaries maintained across different budgets once the iteration budget threshold is satisfied. Such an improvement arises because the boundary is consistently defined by an explicit level set, and the intermediate densities are progressively removed during the steepness scheduling and level-set refinement stage, thus forming a smooth, well-defined geometry. Furthermore, this feature allows a fixed maximum iteration budget to be prescribed without waiting for explicit convergence, provided it is sufficient to establish the primary load-carrying topology. When this condition is met, DB-LSM consistently yields a smooth, well-defined, albeit potentially suboptimal structure, and increasing the iteration budget generally improves structural quality. 
    
    The compliance exhibits a sharp decline of $30.97\%$ between iterations 10 and 30. For maximum iteration budgets of 40--100, the resulting compliance only oscillates without an evident decrease, and the geometry is already clear and meaningful. This suggests that an iteration budget of 40--50 is already sufficient to establish a principal initial topology, allowing the subsequent level-set-based refinement stage to reach a high-quality optimum. For general applications, rather than empirically setting the maximum iteration to ensure that such a budget is satisfied, the plateau detector introduced in section~\ref{sec:plateau-detector} should be utilized for stage switching and early stopping.

    \subsection{2D heterogeneous lattice connection} \label{sec:lattice-conn-dataset-gen}
    
    Cellular metamaterials are architected, porous lattice structures composed of periodically repeated units defined by a representative volume element (RVE). By leveraging the vast design space offered by RVEs, these materials can produce biomimetic mechanical properties, exceptional strength-to-weight ratios and superior energy absorption. Due to the high geometric complexity, their fabrication relies heavily on AM, which necessitates high geometric smoothness and structural quality. For structures composed of heterogeneous or hybrid lattices, the design of interfacial connections is often crucial to the load-bearing performance of the overall structure. Poorly designed transitions may yield slender members, stress concentrations, or even disconnected trusses and isolated fragments that are unmanufacturable. Such defects degrade structural integrity and increase the risk of local failure at the interface. In such problems, classical SIMP suffers from unconverged gray regions, poor solver configurations, and low resolutions. Current approaches include the graded or hybrid infill lattice~\citep{sandersOptimalContinuousMultilattice2021, wangConcurrentDesignConnectable2017} and fluid-based algorithm~\citep{ferroNewFluidbasedStrategy2022a}. The DB-LSM framework offers an effective alternative for addressing such problems. 
    
    \begin{figure}[htbp]
        \centering
        \includegraphics[width=0.7\linewidth]{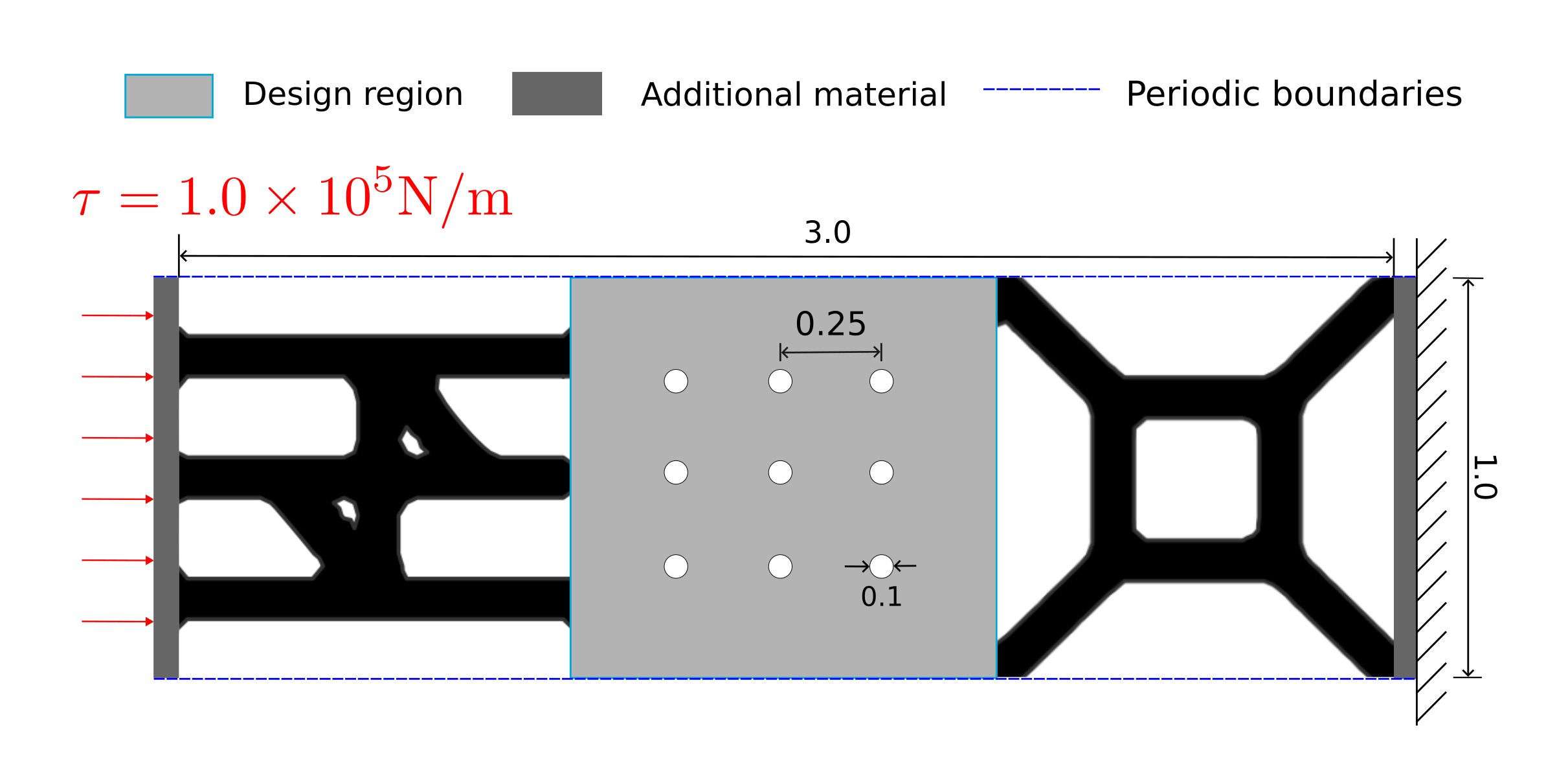}
        \caption{Initial condition of the 2D lattice connection problem, with the whole domain discretized by a $120\times 32$ mesh} 
        \label{fig:latticeconnsample12}
    \end{figure}
    
    To illustrate its practical applications, a lattice compression model was constructed in a $3\times 1$ domain. Two shims with thickness 0.05 are attached on both sides of the structure. A compressive traction $\tau = 1.0 \times 10^{5} \text{N/m}$ is applied on the left shim while the right boundary is fixed. Topology optimization is then performed on a $1 \times 1$ design region with $3\times 3$ holes between a ladder-like cell and a face-centered cell with square nodes at the center, as shown in Fig.~\ref{fig:latticeconnsample12}; the diameter of all struts in both RVEs is 0.1. The entire region was discretized by a $120 \times 32$ mesh. All methods are tested on six target volume fraction settings $V_{f} = 0.2, 0.25, 0.3, 0.4, 0.5$ and $0.65$ with filter radius $r = 3.0 \times h_{\min}$ and a maximum iteration budget of 70 to ensure convergence.  
    
    \begin{figure}[htbp]
    \centering
    \includegraphics[width=0.7\linewidth]{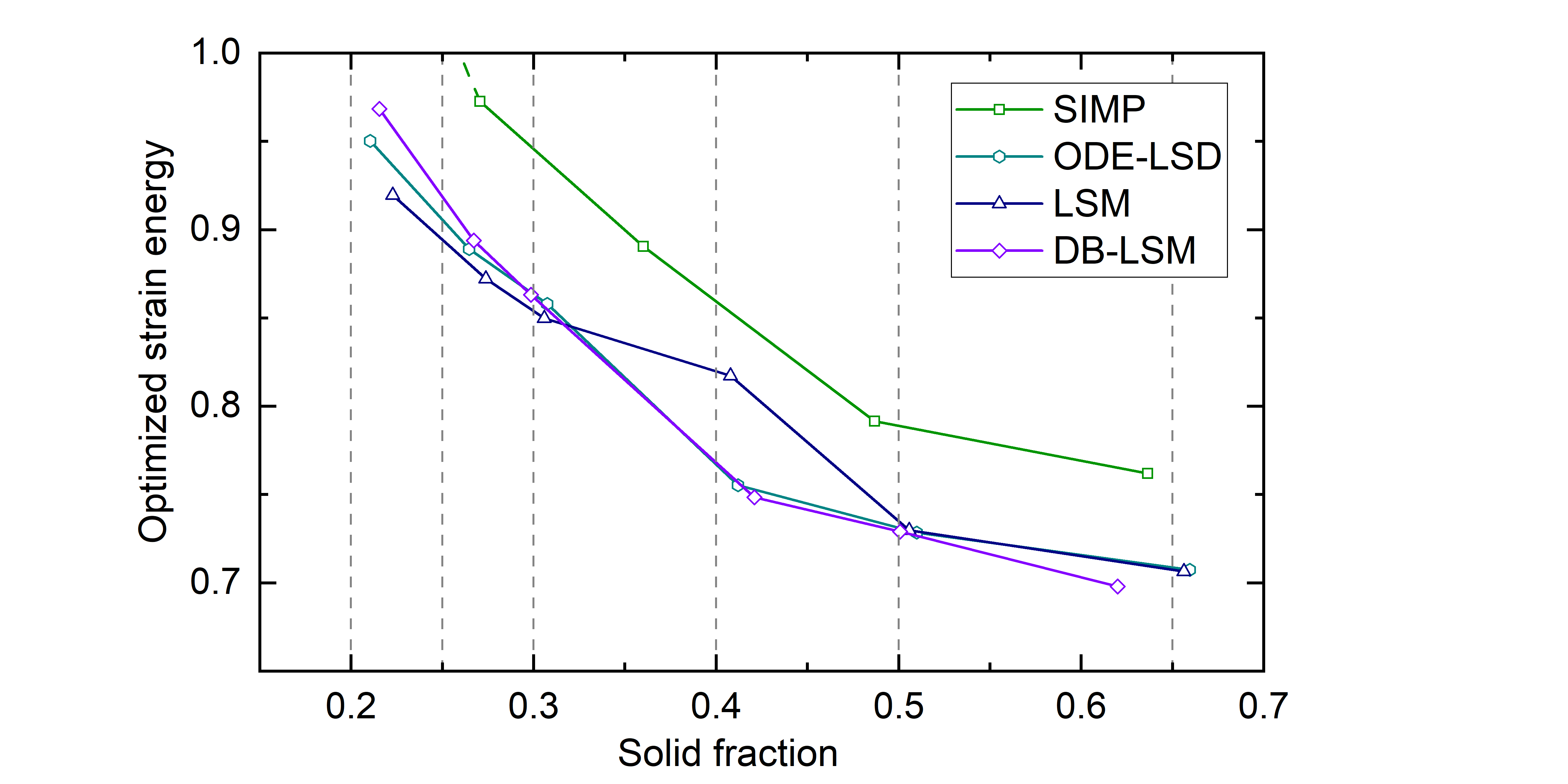}
    \caption{Extracted compliance results for different methods under a variety of volume constraint settings, with six different target $V_{f}$ values marked by gray dashed reference lines}
    \label{fig:cell-conn-final-compliance}
    \end{figure}
    
    Although Fig.~\ref{fig:lbracketbudgetcompare} reports the exact geometry at the prescribed iteration, such a snapshot is not sufficiently reliable in general applications, especially for structural dataset generation, because level-set evolution may still alter or break the key load-bearing members. We therefore apply a method-specific selection criterion that accounts for both convergence and geometric  reliability. A recorded structure at iteration $k$ is considered volume-admissible if its solid fraction satisfies: 
    
    \begin{equation}
    	|V_{s}^{(k)} - V_{f}| < \epsilon_{V}
    \end{equation}
    
    \noindent 
    where $\epsilon_{V}$ is set to $0.025$. For both DB-LSM and classical LSM, the volume-admissible structure with the lowest compliance is selected from the recorded optimization history. The difference lies in the recording window: for DB-LSM, recording starts after the level-set stage has evolved for $t_D = 10$ iterations, whereas for classical LSM, recording is performed throughout the entire optimization process. For SIMP and ODE-LSD, the final-iteration result is used, since the gray-region and volume convergence are evaluated at the end of the optimization.  
    
    \begin{figure}[htbp]
        \centering
        \includegraphics[width=0.9\linewidth]{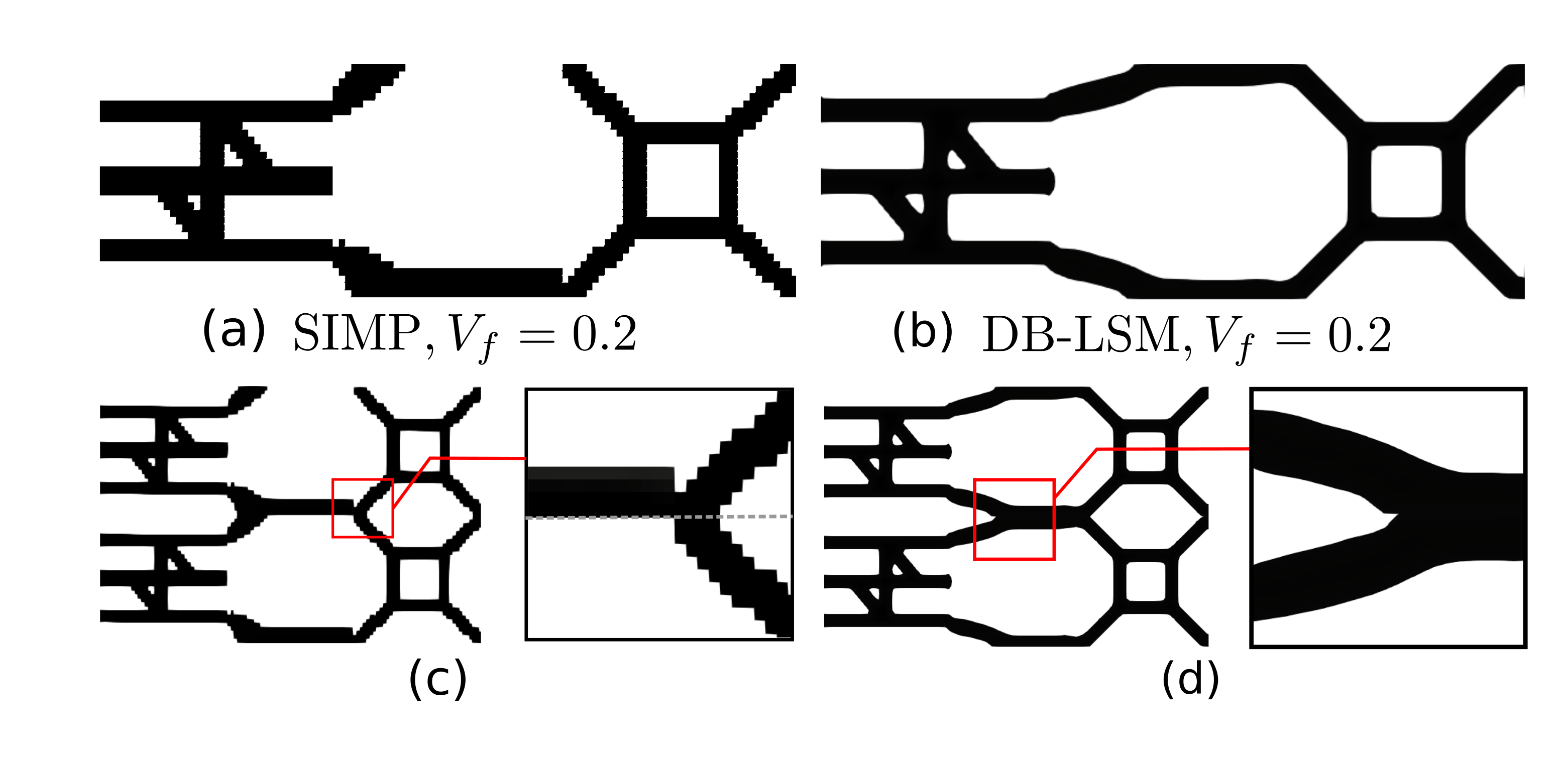}
        \caption{Optimized structure of SIMP (a) and patterned lattice connections (c) at volume fraction $V_{f} = 0.2$; optimized structure of DB-LSM (b) and patterned connections (d) at the same $V_{f}$}
        \label{fig:cellconn-compare-simp}
    \end{figure}
    
    \begin{figure}[htbp]
        \centering
        \includegraphics[width=0.9\linewidth]{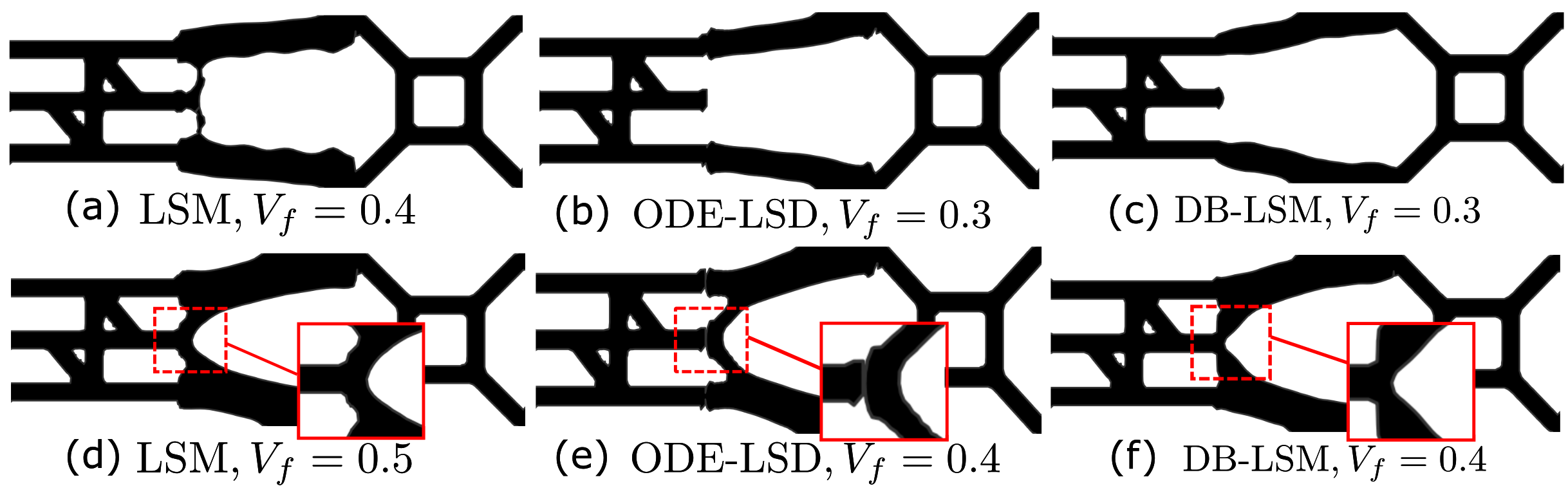}
        \caption{Comparison of topology transformation by LSM, ODE-LSD and DB-LSM} 
        \label{fig:cell-conn-compare-baseline}
    \end{figure}
    
    The final geometries are extracted and compliance values of the optimized structures under different volume fractions are gathered in Fig.~\ref{fig:cell-conn-final-compliance}. DB-LSM yields slightly higher compliance than LSM and ODE-LSD at volume fraction 0.2, but it still shows competitive results with lower compliance when $V_{f} > 0.3$. Besides the worst mechanical performance across all volume fractions, SIMP also fails on geometric grounds. At $V_{f} = 0.2$, the optimized structure of SIMP shows a highly asymmetric structure with sharp broken edges at the connection region due to density-based penalization (see Fig.~\ref{fig:cellconn-compare-simp}), which deteriorates the mechanical performance. In contrast, DB-LSM preserves the main geometric symmetry while yielding only a thin sliver appearing near the periodic surface, which can be readily removed during geometry post-processing. Fig.~\ref{fig:cell-conn-compare-baseline} shows the formation of middle support at different volume fractions. Both DB-LSM and ODE-LSD correctly form the connection to the middle strut between $V_{f} = 0.3$ and $V_{f} = 0.4$, while classical LSM only forms a thin connection at $V_{f} = 0.4$, illustrating that DB-LSM and ODE-LSD have better topology transition capability. While the final compliance values are similar to ODE-LSD, DB-LSM produces smoother connections without apparent material clustering, which further reduces subsequent post-processing efforts. 
    
    \begin{figure}[htbp]
        \centering
        \subfloat[\label{fig:connsample006cellstrutinnersquarevf0}]{
            \includegraphics[width=0.31\linewidth]{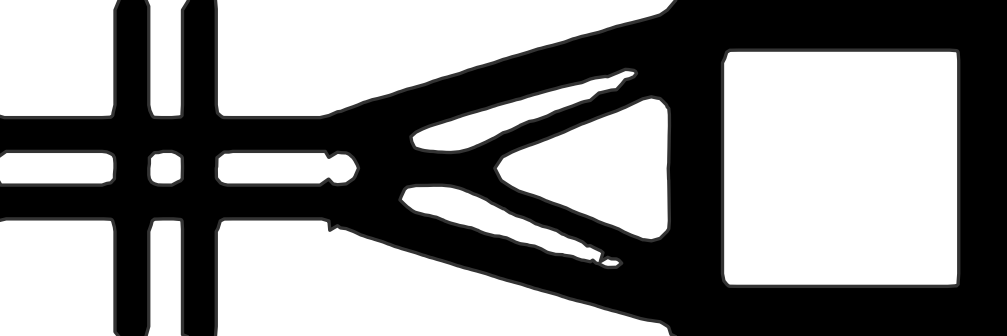}
        }\hfill
        \subfloat[\label{fig:connsample047centercrosscellstrutvf0}]{
            \includegraphics[width=0.31\linewidth]{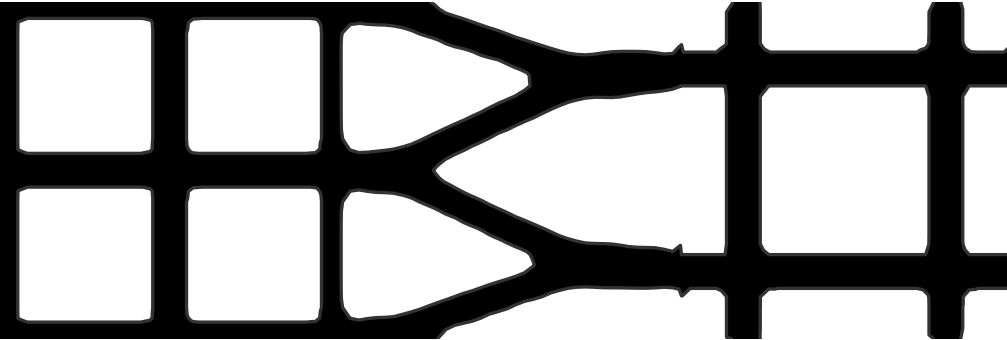}
        }\hfill
        \subfloat[\label{fig:connsamplehexagonstarinnersquarevf0}]{
            \includegraphics[width=0.31\linewidth]{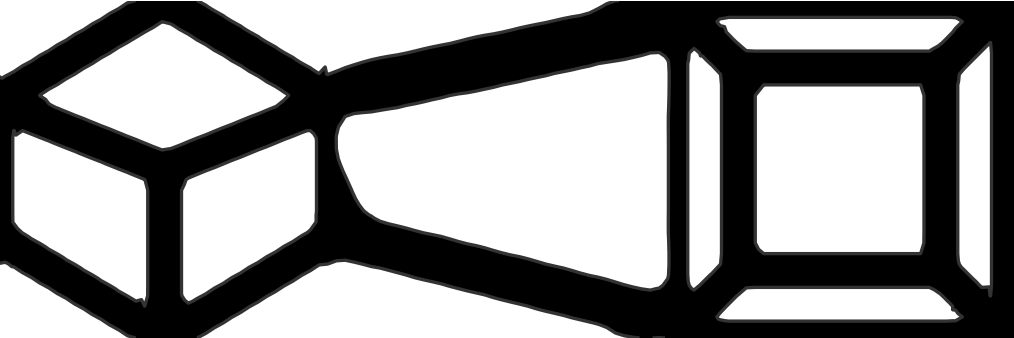}
        }
        \caption{Representative connection samples from the generated structural dataset: 
            (a) cell-strut and square, (b) center-cross square and cell-strut, and (c) hexagon-star and inner-square.}
        \label{fig:classical-connection-samples}
    \end{figure}
    
    
    We also generate a 2D heterogeneous lattice connection dataset of 50 samples to demonstrate the generalization ability of our framework. In dataset generation, $r = 1.5 \times h_{\min}$ is applied for better detail preservation. This dataset can be generated by running code in the repository. Fig.~\ref{fig:classical-connection-samples} provides three representative samples. DB-LSM correctly links heterogeneous lattice cells with clean, crisp connections and also handles structural asymmetry, yielding smooth boundaries and AM-friendly structures. 

    \subsection{3D heterogeneous lattice connection} \label{sec:lattice-conn-dataset-gen-3d}
    
    A 3D heterogeneous lattice connection example is provided to examine the efficiency and demonstrate the capability of the DB-LSM framework in 3D problems. The design region dimensions are the same as in the  2D example, except that the width in the $z$ direction is 1. A traction $\tau = 1.0 \times 10^{5} \mathrm{N/m^{2}}$ is applied at the left shim. We generate a connection between a body-centered cubic (BCC) cell and a Kelvin cell, with the strut diameter of both cells set to $0.15$. The entire domain is discretized using an $80 \times 28 \times 28$ mesh. Two initial conditions are considered: $3 \times 3$ holes with diameter $0.08$ and $5 \times 5$ holes with diameter $0.04$. Unless otherwise specified, all the results below are obtained with $r=1.5\times h_{\min}$. 
    
\begin{figure}[htbp]
        \centering
        \includegraphics[width=0.7\linewidth]{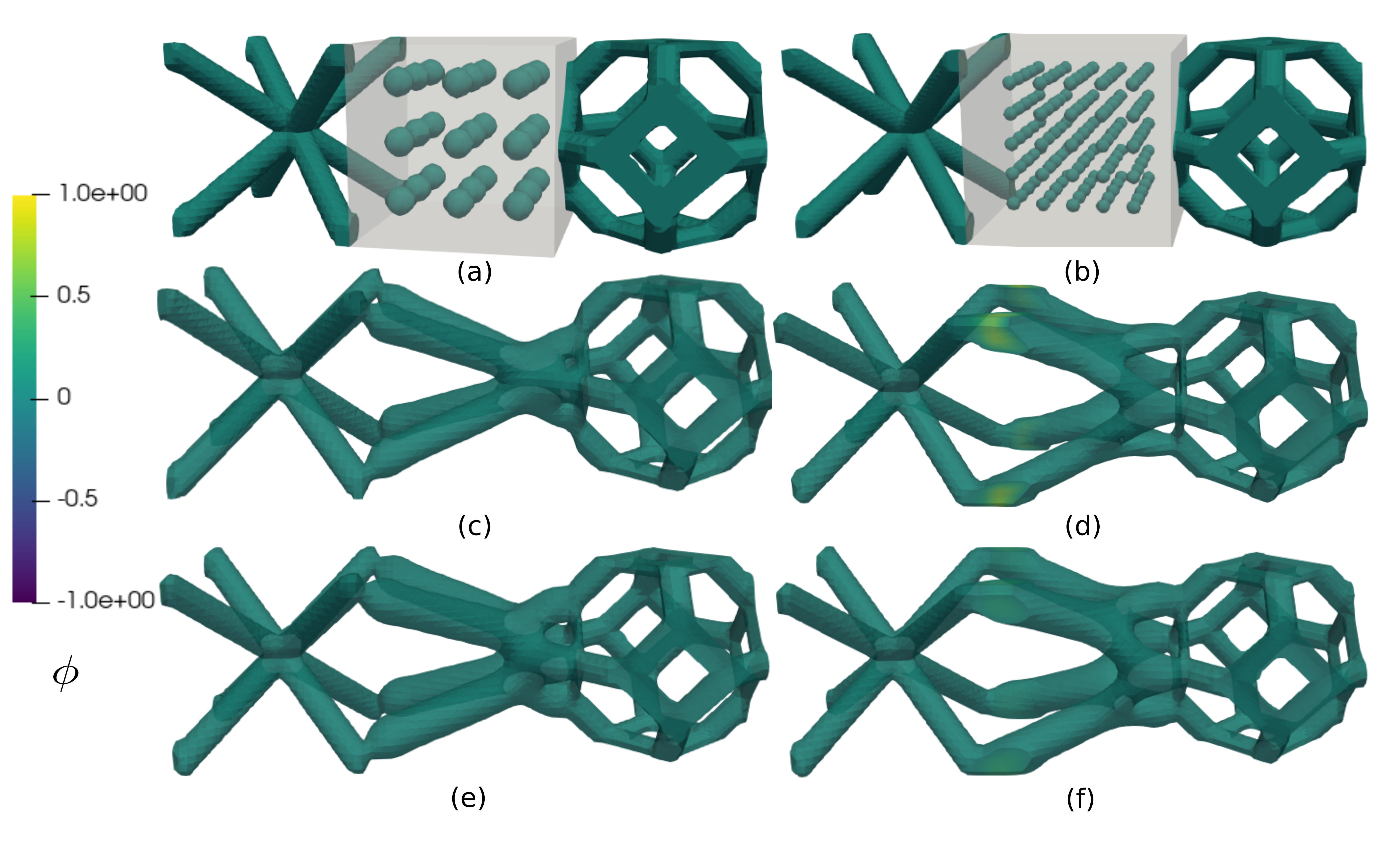}
        \caption{Initial hole configurations for the $3 \times 3$ holes (a) and $5 \times 5$ holes (b) cases. Optimized connection structures obtained by DB-LSM at $V_{f} = 0.10$ with $3\times 3$ holes (c) and $5\times5$ holes (d), and at $V_{f} = 0.15$ with $3\times 3$ holes (e) and $5 \times 5$ holes (f)}  
        \label{fig:cell-conn-3d-result-r15}
    \end{figure}

    The optimization is performed on target volume fractions $0.10$ and $0.15$, as shown in Fig.~\ref{fig:cell-conn-3d-result-r15} (a--f). Under both initial conditions, DB-LSM forms connected structures between two cells with clean load paths. Under an initial condition of $3\times 3$ holes, the optimized structure exhibits thin connections near BCC strut tips, while the main load paths are clean and the structures are sound. With the $5 \times 5$ initial hole condition, DB-LSM produces well-connected structures without such artifacts at both volume fractions. This is consistent with the known sensitivity of LSM-based methods, where an initial condition with a porous structure often provides a more reasonable result. 
    
\begin{figure}[htbp] 
        \centering
        \includegraphics[width=0.7\linewidth]{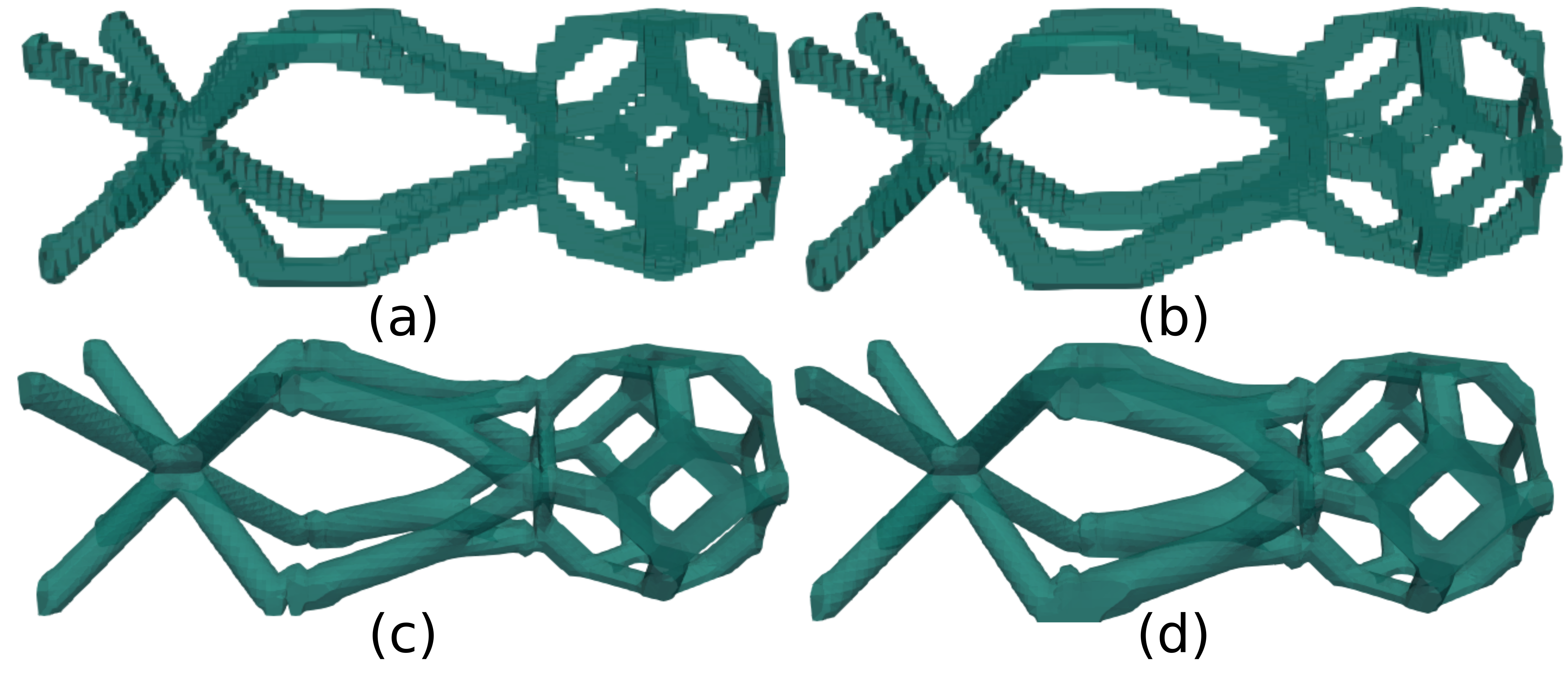}
        \caption{Optimized structures of SIMP at $V_{f}=0.10$ (a) and $0.15$ (b) and ODE-LSD at $V_{f} = 0.1$ (c) and $0.15$ (d)}
        \label{fig:latticeconnbaselineresults3d}
    \end{figure}

    Fig.~\ref{fig:latticeconnbaselineresults3d} shows the optimized results of SIMP and ODE-LSD, with the final compliance values and solid fractions summarized in Table~\ref{tab:cell-conn-3d-results}. Under the given resolution, SIMP yields a coarse connection with higher compliance of $8.9887 \text{J}$ at volume fraction $V_{f} = 0.10$.  ODE-LSD produces reasonable structures with lower solid fractions than DB-LSM. However, ODE-LSD exhibits material clustering and partially detached surfaces at the connection junctions. DB-LSM with $5 \times 5$ initial holes yields structures with the lowest compliance $5.8754\text{J}$ and $5.6303 \text{J}$ at $V_{f} = 0.10$ and $V_{f} = 0.15$, respectively. In these tests, DB-LSM with $5\times 5$ initial holes produced smooth, well-resolved transitions at connection tips across both volume fraction configurations. The lower compliance of the $5\times5$ cases was obtained at higher extracted solid fractions than those of ODE-LSD. 
    
    \begin{table}[htbp]
        \centering
        \caption{Optimization results for 3D heterogeneous lattice connection under filter radius $r=1.5 \times h_{\min}$.}
        \label{tab:cell-conn-3d-results}
        \begin{tabular}{llcc}
            \toprule
            Solution & $V_f$ & Compliance & Solid Fraction \\
            \midrule
            SIMP & 0.10 & 8.9887 &  0.061 \\
            SIMP & 0.15 & 6.2145 & 0.116  \\
            ODE-LSD & 0.10 & 6.0705 & 0.095 \\
            ODE-LSD & 0.15 & 5.7502 & 0.150 \\
            DB-LSM ($3\times3$ holes) & 0.10 & 6.2463 & 0.109 \\
            DB-LSM ($3\times3$ holes) & 0.15 & 5.7907  & 0.156 \\
            DB-LSM ($5\times5$ holes) & 0.10 & 5.8754 & 0.117 \\
            DB-LSM ($5\times5$ holes) & 0.15 & 5.6303 & 0.165 \\
            \bottomrule
        \end{tabular}
    \end{table}
    
    
    Table~\ref{tab:cell-conn-3d-time-cmp} summarizes the time costs of different methods on the 3D lattice connection problem. The DB scheme in DB-LSM takes $22.96 \mathrm{s}$ per iteration on average, achieving a $60.4\%$ reduction in time cost compared with the LSM scheme. Relative to SIMP, the DB scheme adds only a $1.35\%$ time cost, which is negligible in practice. It should be noted that, due to the inclusion of the LSM stage, the total solution time cost can be twice that of SIMP. However, the LSM stage serves primarily for boundary refinement and is fully adjustable. We remark that the computational cost can be further reduced by substituting the H-J scheme with the ODE-based update from ODE-LSD, which can offer an additional 2--3$\times$ speedup in the last stage. 
    
    \begin{table}[htbp]
        \centering
        \caption{Average per-iteration wall-clock time costs of different methods on the 3D lattice connection example}
        \label{tab:cell-conn-3d-time-cmp} 
        \begin{tabular} {lc}
            \toprule  
            Method & Per-iteration cost (s/iter) \\ 
            \midrule  
            SIMP  & 22.65 \\ 
            ODE-LSD &  22.86 \\
            DB-LSM (DB scheme) & 22.96 \\ 
            DB-LSM (H-J scheme) & 58.06 \\ 
            \bottomrule 
        \end{tabular}
    \end{table}

    \subsection{Alcoa aircraft bracket} \label{sec:alcoa-aircraft-bracket}
    
\begin{figure}[htbp] 
        \centering
        \includegraphics[width=0.7\linewidth]{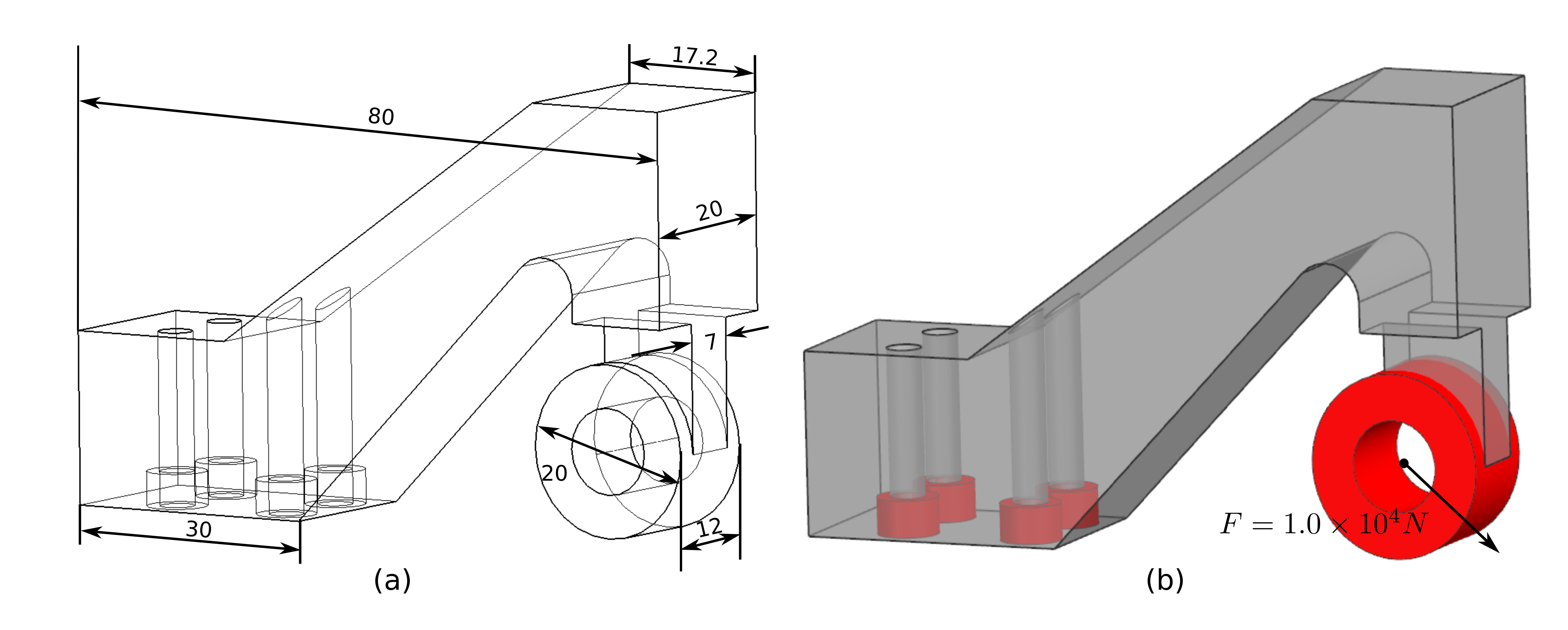}
        \caption{(a) Geometry of the Alcoa aircraft bracket with dimensions in centimeters; (b) loading condition and design domain, where the red regions are excluded}
        \label{fig:alcoa-bracket-init-condition}
    \end{figure}

    As a final example, DB-LSM was applied to the Alcoa aircraft bracket to further validate its robustness on complex engineering geometries. This example is modified from~\citet{zhangTopologyOptimizationElastic2022}. The initial geometry is shown in Fig.~\ref{fig:alcoa-bracket-init-condition} (a), with the load condition and design region illustrated in Fig.~\ref{fig:alcoa-bracket-init-condition} (b). The structure is embedded in a box domain discretized by an $80 \times 30 \times 50$ mesh. A force of $F = 10~\mathrm{kN}$ acts $45^{\circ}$ below the positive $x$-axis and is distributed on the inner surface of the ring, while the bolts are fully fixed. The optimization is performed under a density filter radius of $r = 1.5 \times h_{\min}$, and the target volume fraction is set to $V_{f} = 0.2$. The maximum iteration number is 100 for all methods. For DB-LSM, the three stages are assigned iteration percentages $50\%$, $30\%$, and $20\%$, respectively, to reduce computational cost. 
    
\begin{figure}[htbp]
		\centering
		\includegraphics[width=0.9\linewidth]{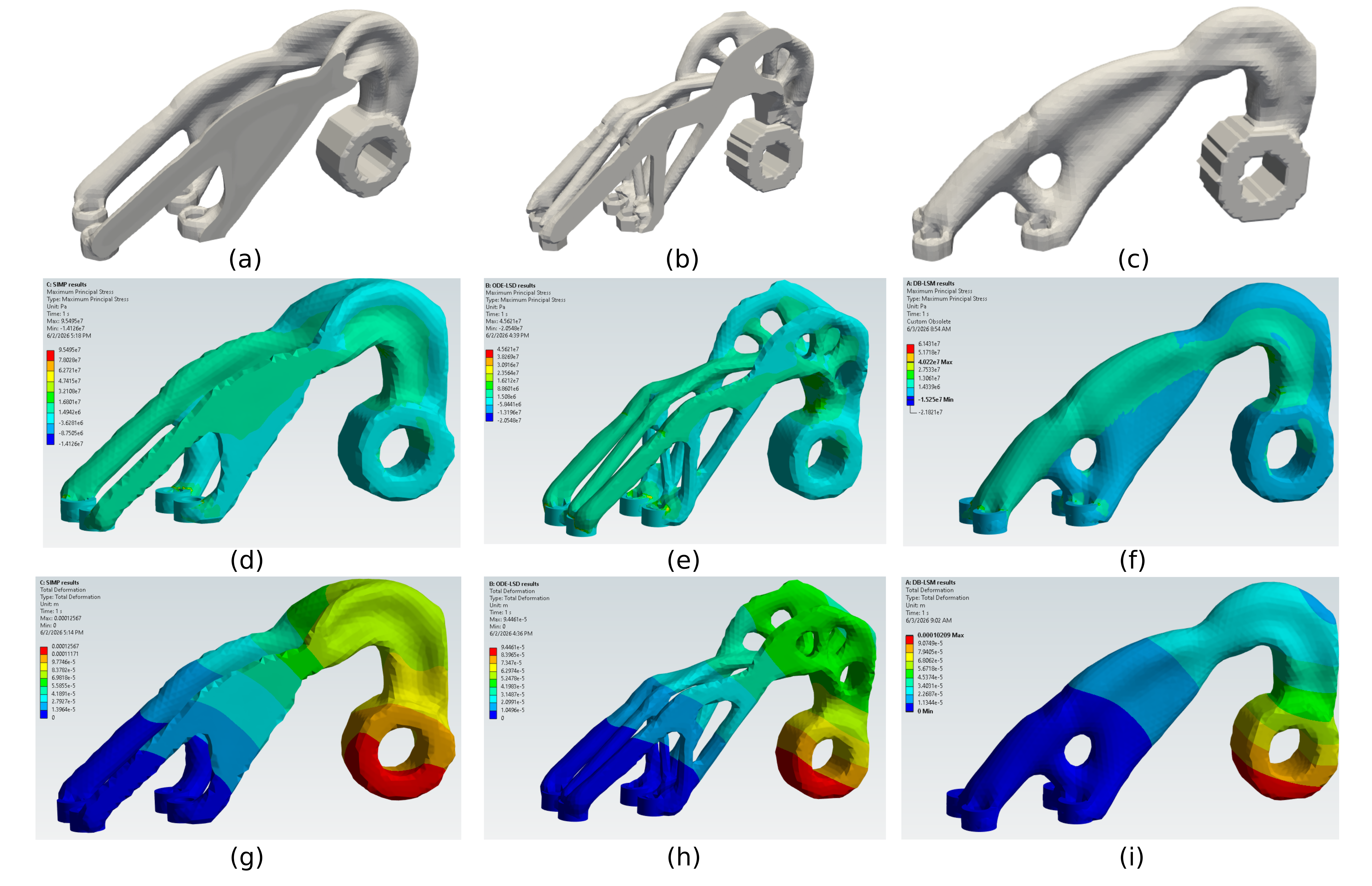}
		\caption{Optimized shapes obtained by SIMP (a), ODE-LSD (b), and DB-LSM (c), with corresponding maximum principal stress (d--f) and displacement fields (g--i)}
		\label{fig:alcoabracketcompare}
	\end{figure}

    The optimized structures obtained by each method are shown in Fig.~\ref{fig:alcoabracketcompare} (a--c), with corresponding maximum principal stress and displacement fields shown in (d--f) and (g--i), respectively. To assess the fidelity and mechanical performance, the level-set surfaces are extracted and exported in STL format, then imported into ANSYS for independent finite element analysis with a mesh size of $5~\mathrm{mm}$. The resulting strain energies computed by FEniCSx and ANSYS are compared in Table~\ref{tab:alcoa_method_comparison}. Among all three methods, DB-LSM achieves the lowest strain energy of $0.3434 \text{J}$ in ANSYS, outperforming both SIMP $(0.4925\,\text{J})$ and ODE-LSD ($0.3682\,\text{J}$), while the final mass is approximately $5\%$ higher than that of ODE-LSD. This illustrates that, in a practical engineering problem, DB-LSM still produces competitive results. 
    
    \begin{table}[htbp]
    	\centering
    	\caption{Optimized results of different methods, with ANSYS values obtained after geometric reconstruction and post-processing.}
    	\label{tab:alcoa_method_comparison}
    	\begin{tabular}{lcccc}
    		\toprule
    		Method 
    		& \makecell{Strain Energy (J) \\ (FEniCSx)} 
    		& \makecell{Strain Energy (J) \\ (ANSYS)} 
    		& \makecell{Solid Fraction \\ (FEniCSx)} 
    		& \makecell{Final Mass (kg) \\ (ANSYS)} \\
    		\midrule
    		SIMP    & 0.5126 & 0.4925 & 0.1674 & 76.555 \\
    		ODE-LSD & 0.3541 & 0.3682 & 0.2082 & 85.957 \\
    		DB-LSM  & 0.3022 & 0.3434 & 0.2178 & 90.591 \\
    		\bottomrule
    	\end{tabular}
    \end{table} 
    
    \section{Conclusions} \label{sec:conclusion}
    
    
    This paper presents a DB-LSM framework for topology optimization. A dynamic level-set mapping strategy is introduced, targeting the prescribed mapped-density volume at each iteration while preserving geometry fidelity. Based on this mapping, a density-bridged level-set updating scheme is proposed. It treats the LSF as the design variable and evolves it through differences or gradients computed in the density field by sensitivity transfer. To prevent the surface from drifting when a projection filter is applied, the TPF is designed to promote polarization while keeping the zero iso-surface intact. 
    
    
    The DB-LSM framework utilizes the objective computed on the mapped density field, allowing the iteration process to switch between the fast DB scheme for global exploration and H-J for boundary refinement while keeping the optimization target consistent. The solution progressively converges to the level-set form through $\beta$ scheduling. By integrating the H-J scheme into the final stage of iterations, the DB-LSM framework produces smooth structural boundaries under different maximum iteration budgets without requiring an explicit convergence criterion. This makes it naturally compatible with fixed-budget automated design workflows, provided that the prescribed budget is sufficient for the main structural layout to develop. 
    
    As a level-set-based framework, DB-LSM remains sensitive to initial conditions, though such sensitivity is substantially relaxed compared with classical LSMs through global exploration steps, maintenance of gray-scale transition regions, the hole nucleation mechanism, and Hilbertian velocity extension. Since the element-wise sensitivity transfer lacks hole nucleation ability away from boundaries, a poor initial condition can produce degenerate topologies; in such cases, an explicit hole generation technique based on the topological derivative can be applied to improve nucleation. The gradient-based sensitivity transfer can generate holes automatically once the gradient clipping is correctly applied. While classical LSM often requires a carefully designed initial condition, a reasonable hole layout is often sufficient for the DB-LSM framework to converge to a well-formed result.

    The DB-LSM framework takes advantage of the effective global optimization ability of SIMP and preserves the smooth, well-defined boundary representation of LSM. In the numerical examples presented in the paper, DB-LSM effectively suppresses the unconverged gray-scale region on sharp re-entrant corners, avoiding the broken structures that can appear in classical SIMP after extraction by $\rho = 0.5$. The framework is also successfully applied to both 2D and 3D heterogeneous lattice connection problems. Compared with SIMP, DB-LSM achieves better symmetry and stability at low volume fractions. Compared with ODE-LSD, it delivers competitive compliance performance while maintaining smooth connections at strut tips when a suitable initial condition is provided. Finally, DB-LSM shows promising results when extended to a 3D problem with complex load and boundary conditions, demonstrating its potential for engineering applications. With regard to efficiency and performance, DB-LSM incurs only a $1.35\%$ increase in per-iteration cost compared to classical SIMP in the 3D case, while producing smooth, AM-friendly structures with fast convergence and reduced post-processing effort, making it especially suited for structural dataset generation. 
    
    Future research may explore the application of this framework to broader topology optimization problems beyond strain energy minimization. Potential directions include multiphysics applications, such as thermo-mechanical design, as well as incorporation of additional geometry regularization and manufacturability constraints, including minimum feature size, overhang angle, smooth connectivity and fabrication-oriented design requirements. Further research may also consider high-strength heterogeneous lattice connections under complex load cases, which could support multi-lattice embedding techniques for lightweight aero-engine design. Another promising direction is the use of the DB-LSM framework to generate high-quality lattice connection datasets for constructing deep-learning-based networks, which can be further integrated into generative design workflows for engineering structures.  

    \backmatter  
    
	\begin{appendices}
        \renewcommand{\theHequation}{\Alph{section}.\arabic{equation}}
        \section{Selection for the exclusion margin}\label{app:exclusion-margin-proof}
        
        The mapping function $\mathcal{H} (\phi, \alpha , \beta, \gamma)$ proposed in Eq.~\ref{eq:mapping_func} is a Heaviside-like function. In this appendix, we briefly analyze the trend of $\mathcal{V}(\alpha)$, then examine a degenerate case when the scale parameter $\alpha \to V_{f}$. Finally, we discuss how such a case is circumvented and estimate a margin $\delta_{m}$ for promoting monotonicity of $\mathcal{V}(\alpha)$.   
        
        For $\mathcal{H} (\phi, \alpha, \beta, \gamma)$, $\alpha > V_{f}$ is necessary since it only keeps Heaviside-like properties with $\mathcal{H}(0) = V_{f}$ when $\gamma > 0$. Since we need to find an $\alpha$ satisfying the volume constraint, it would be much easier if $\mathcal{H}$ were monotonic with respect to $\alpha$. However, for $\alpha \in (V_{f}, 1]$, $\mathcal{V}(\alpha)$ is not a monotonic function. 
        
        First, we need to ensure that the mapping function is small enough in the void region. For $\epsilon e^{\beta}>V_{f}$, a conservative sufficient bound for $\mathcal{H}(\phi=-1)\leq\epsilon$ is given below: 
        
        \begin{equation}
            \delta_{m} \geq \frac{V_{f}^{2}}{ \epsilon e^{\beta} - V_{f}} 
        \end{equation}
        
        For $\epsilon=0.01$, $\beta=8$, and $V_{f}=0.4$, the conservative bound is approximately $0.00544$.
        
        To give a sufficient condition, when $\alpha = V_{f}$, we have $\gamma = 0$, and the mapping function degenerates to a constant: 
        
        \begin{equation}
            \mathcal{H} (\alpha = V_{f}) = V_{f}  \qquad  \mathcal{V}(V_{f}) = V_{obj} 
        \end{equation}
        
        Taking the derivative of $\mathcal{H}$ w.r.t. $\alpha$, the result is:   
        
        \begin{equation} \label{eq:mapping-alpha-derivative}
        \frac{ d \mathcal{H} }{ d \alpha }  =  \frac{1 - e^{-\beta \phi}}{ (1 + \gamma e^{- \beta \phi})^{2} }  = \frac{\mathcal{H}^{2}}{\alpha^{2}} (1 - e^{- \beta \phi} )
        \end{equation}
            
        \begin{figure}
            \centering
            \includegraphics[width=0.7\linewidth]{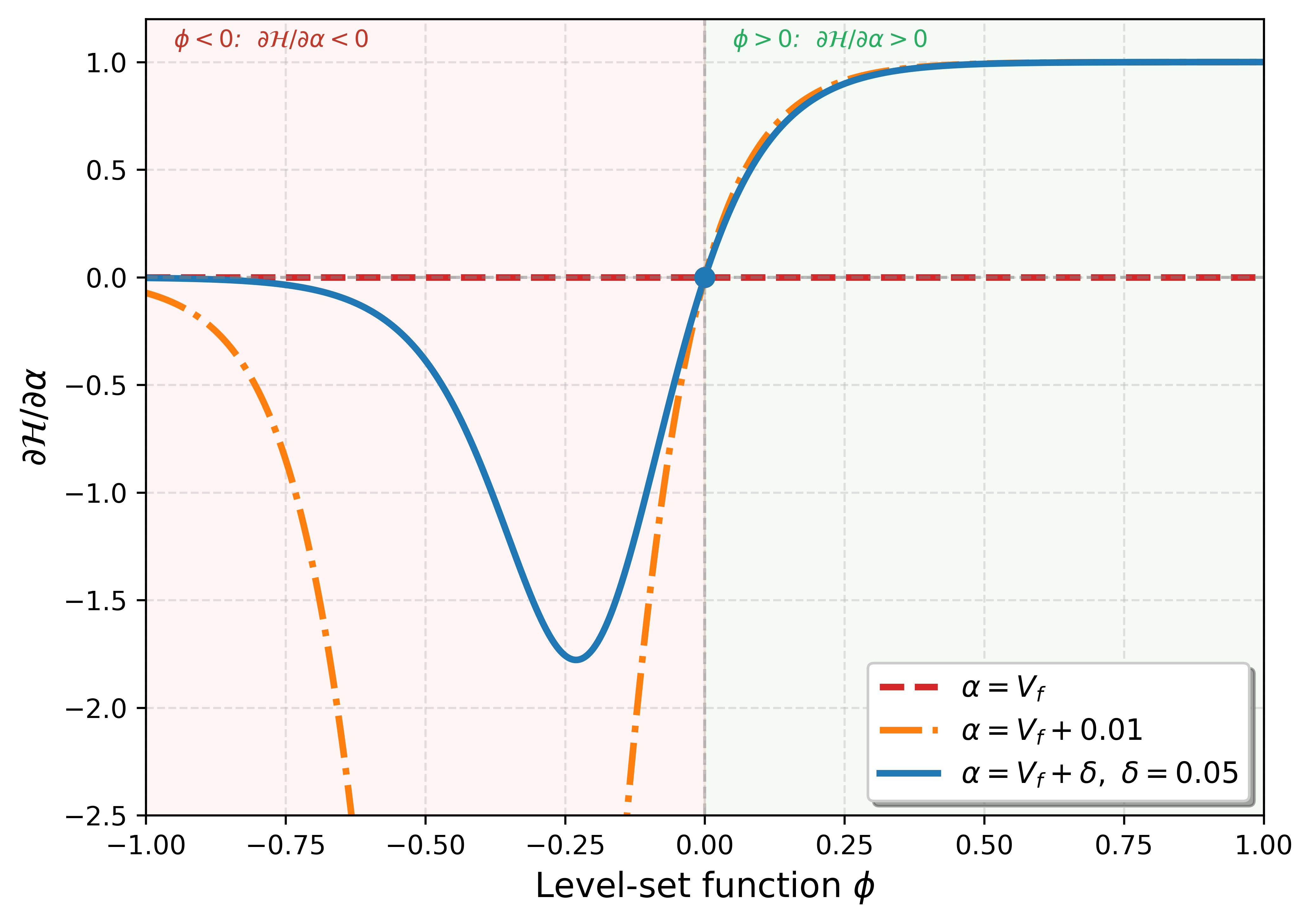}
            \caption{Derivative of the mapping function $\mathcal{H}$ with respect to the scale parameter $\alpha$ under different exclusion margins $\delta_{m}$}
            \label{fig:alphasensitivityplot}
        \end{figure}
        
        As shown in Fig.~\ref{fig:alphasensitivityplot}, $\frac{\partial \mathcal{H}}{\partial \alpha} < 0$ when $\phi < 0$, so the void region contributes negatively to $\mathrm{d}\mathcal{V}/\mathrm{d}\alpha$. On the admissible interval $[V_{f}+\delta_{m},1]$, continuity of $\mathcal{V}(\alpha)$ guarantees a root of $\mathcal{V}(\alpha)=\mathcal{V}_{\text{obj}}$ when $\mathcal{V}_{\text{low}}\leq\mathcal{V}_{\text{obj}}\leq\mathcal{V}_{\text{up}}$.  
        
        In the near-solid case, the intersection points lie in $(V_{f}, V_{f} + \delta_{m})$, and in the full-solid case the derivative remains positive. In that case, we can still take $\alpha = V_{f} + \delta_{m}$ in Eq.~\ref{eq:alpha_cases} directly as a physically admissible choice, although the mapped volume can exceed the target. As iterations proceed and material is removed, the intersection point moves out of this range automatically.
        
        To give a reasonable threshold for margin $\delta_{m}$, the following derivative should be satisfied: 
        
        \begin{equation} \label{eq:alpha-derivative-split}
            \frac{d \mathcal{V}}{d \alpha}= \int_{(D\setminus\Omega)\setminus\Gamma^{-}} \frac{ d  \mathcal{H} }{ d \alpha } d\Omega + \int_{\Gamma^{-}} \frac{ d \mathcal{H} }{ d \alpha }  d \Omega  +  \int_{\Gamma^{+}}  \frac{ d \mathcal{H} }{ d \alpha }  d\Omega  +  \int_{\Omega\setminus\Gamma^{+}} \frac{ d \mathcal{H} }{ d \alpha } d\Omega  > 0 
        \end{equation}
        
        \noindent 
        where $\Gamma_{+}$ is selected by $\frac{d \mathcal{H}}{d \alpha} < 1- \epsilon$. Since the contribution of the third term is positive and negligible compared with the fourth term, we can omit it for a conservative bound.
        
        Consider the case that $\alpha = V_{f} + \delta_{m}$. We know $\gamma = \frac{\delta_{m}}{V_{f}}$. To ensure the monotonicity of $\mathcal{V}$ for the solid ($\phi = 1$) and void regions ($\phi=-1$), we can take minimal limits of $\beta \geq 8$ and $\gamma \geq 0.01$. Then $e^{\beta}$ and $\gamma e^{\beta}$ are both large enough compared to 1. 
        
        \begin{align} \label{eq:alpha-approximation}
            & \frac{ d  \mathcal{H} }{ d \alpha } \Big|_{\phi = -1 } = \frac{1 - e^{\beta}}{ (1 + \gamma e^{\beta})^{2}} \approx  - \frac{1}{\gamma^{2}} e^{-\beta} \\ 
            & \frac{ d  \mathcal{H} }{ d \alpha } \Big|_{\phi = 1 } = \frac{1 - e^{- \beta}}{(1 + \gamma e^{- \beta })^{2}} \approx 1
        \end{align} 
        
        Substituting Eq.~\ref{eq:alpha-approximation} into Eq.~\ref{eq:alpha-derivative-split}, the derivative becomes: 
        
        \begin{equation}
            V_{\text{solid}} + \underbrace{\int_{\Gamma^{-}} \frac{1 - e^{-\beta \phi}}{(1 + \gamma e^{-\beta \phi})^{2}} \, d\Omega}_{I_2} 
            - \frac{V_{f}^{2}}{\delta_{m}^{2}} e^{-\beta} V_{\text{void}} > 0 
        \end{equation}
        
        Since the level-set function is normalized, we split the integral of the second part into a parametric integral along the normal direction. Knowing that $\phi \in (-1, 0)$, we have: 
        
        \begin{equation}
            I_{2} \geq  \frac{1}{\gamma^{2}}\int_{\Gamma^{-}} \frac{1 - e^{ - \beta \phi }}{ e^{- 2 \beta \phi}} d\Omega  \approx \frac{ |\partial  \Omega_{\Gamma} |}{\gamma^{2}}\int_{-1}^{0}  (  e^{2\beta \phi} - e^{\beta \phi} )  d \phi = - \frac{( 1- e^{-\beta})^{2}}{2 \beta } \frac{|\partial  \Omega_{\Gamma}|}{\gamma^{2}}
        \end{equation}
        \noindent 
        where $|\partial \Omega_{\Gamma}|$ is the element area near the surface. After some straightforward calculation: 
        
        \begin{equation}
            \delta_{m} > V_{f} \sqrt{ e^{- \beta } \frac{V_{\text{void}}}{V_{\text{solid}} } + \frac{(1 - e^{-\beta})^{2}}{2 \beta } \frac{|\partial  \Omega_{\Gamma}|}{ V_{\text{solid}}}}  
        \end{equation}
        
        Here the term with $e^{-\beta}$ is still negligible, which yields:
        
        \begin{equation}
            \delta_{m} > V_{f} \sqrt{\frac{1}{2 \beta} \frac{\left| \partial  \Omega_{\Gamma}\right|}{V_{\text{solid}}}}
        \end{equation}
        
        \begin{remark}
            This estimate is derived for the unclamped mapped volume $\mathcal{V}$.
        \end{remark}
       
		
		
		
	\end{appendices}
	

    \section*{Declarations}
    
    \bmhead{Supplementary information}
    
    Lists of nomenclature and symbolic representations are provided as supplementary information for reviewers' convenience. 
    
    \bmhead{Acknowledgments}
    
    The authors acknowledge funding from the National Natural Science Foundation of China (Grant No. 52475284).
    
    \bmhead{Conflict of interest}
    
    The authors declare no conflict of interest.
    
    \bmhead{Data Availability Statement}
    The results can be reproduced using the code and instructions provided under ``Replication of Results''. Necessary data can also be made available on reasonable request. 
    
    \bmhead{Replication of Results}
     
    The source code for the framework used to reproduce all the results presented in this paper is implemented in FEniCSx~\citep{barattaDOLFINxNextGeneration2023} and is openly available at  \href{https://github.com/FRIEDparrot/DB-LSM}{https://github.com/FRIEDparrot/DB-LSM} under AGPLv3 License. 
    
    \bmhead{Funding}
    This work was supported by the National Natural Science Foundation of China (Grant No. 52475284).
    
    \bmhead{Ethics approval and consent to participate}
    Not applicable 
    
	%
	%
	%
	%
    
	\bibliography{DB_LSM}

\begin{thebibliography}{57}
\providecommand{\natexlab}[1]{#1}
\providecommand{\url}[1]{{#1}}
\providecommand{\urlprefix}{URL}
\providecommand{\doi}[1]{\url{https://doi.org/#1}}
\providecommand{\eprint}[2][]{\url{#2}}
 \bibcommenthead

\bibitem[{Allaire et~al.(1997)Allaire, Bonnetier, Francfort, and
  Jouve}]{allaireShapeOptimizationHomogenization1997}
Allaire G, Bonnetier E, Francfort G, et~al (1997) Shape optimization by the
  homogenization method. Numerische Mathematik 76:27--68.
  \doi{10.1007/s002110050253}

\bibitem[{Allaire et~al.(2004)Allaire, Jouve, and
  Toader}]{allaireStructuralOptimizationUsing2004}
Allaire G, Jouve F, Toader AM (2004) Structural optimization using sensitivity
  analysis and a level-set method. Journal of Computational Physics
  194(1):363--393. \doi{10.1016/j.jcp.2003.09.032}

\bibitem[{Allaire et~al.(2005)Allaire, de~Gournay, Jouve, and
  Toader}]{allaireStructuralOptimizationUsing2005}
Allaire G, de~Gournay F, Jouve F, et~al (2005) Structural optimization using
  topological and shape sensitivity via a level set method. Control and
  Cybernetics 34

\bibitem[{Allaire et~al.(2014)Allaire, Dapogny, and
  Frey}]{allaireShapeOptimizationLevel2014}
Allaire G, Dapogny C, Frey P (2014) Shape optimization with a level set based
  mesh evolution method. Computer Methods in Applied Mechanics and Engineering
  \doi{10.1016/j.cma.2014.08.028}

\bibitem[{Allaire et~al.(2021)Allaire, Dapogny, and
  Jouve}]{allaireChapter1Shape2021}
Allaire G, Dapogny C, Jouve F (2021) Shape and topology optimization. In:
  Bonito A, Nochetto RH (eds) Geometric {Partial} {Differential} {Equations} -
  {Part} {II}, vol~22. Elsevier, Amsterdam, p 1--132,
  \doi{10.1016/bs.hna.2020.10.004}

\bibitem[{Allen and Cahn(1979)}]{allenMicroscopicTheoryAntiphase1979}
Allen SM, Cahn JW (1979) A microscopic theory for antiphase boundary motion and
  its application to antiphase domain coarsening. Acta Metallurgica
  27(6):1085--1095. \doi{10.1016/0001-6160(79)90196-2}

\bibitem[{Amstutz(2021)}]{IntroductionTopologicalDerivative2021}
Amstutz S (2021) An introduction to the topological derivative. Engineering
  Computations 39(1):3--33. \doi{10.1108/EC-07-2021-0433}

\bibitem[{Andreasen et~al.(2020)Andreasen, Elingaard, and
  Aage}]{andreasenLevelSetTopology2020}
Andreasen CS, Elingaard MO, Aage N (2020) Level set topology and shape
  optimization by density methods using cut elements with length scale control.
  Structural and Multidisciplinary Optimization 62(2):685--707.
  \doi{10.1007/s00158-020-02527-1}

\bibitem[{Baratta et~al.(2023)Baratta, Dean, Dokken, Habera, Hale, Richardson,
  Rognes, Scroggs, Sime, and Wells}]{barattaDOLFINxNextGeneration2023}
Baratta IA, Dean JP, Dokken JS, et~al (2023) {DOLFINx}: the next generation
  {FEniCS} problem solving environment. preprint \doi{10.5281/zenodo.10447666}

\bibitem[{Bendsøe and Sigmund(2004)}]{bendsoeTopologyOptimizationTheory2004}
Bendsøe M, Sigmund O (2004) Topology optimization. {Theory}, methods, and
  applications. 2nd ed., corrected printing. \doi{10.1007/978-3-662-05086-6}

\bibitem[{Bendsøe(1989)}]{bendsoeOptimalShapeDesign1989}
Bendsøe MP (1989) Optimal shape design as a material distribution problem.
  Structural optimization 1(4):193--202. \doi{10.1007/BF01650949}

\bibitem[{Bendsøe and Kikuchi(1988)}]{bendsoeGeneratingOptimalTopologies1988a}
Bendsøe MP, Kikuchi N (1988) Generating optimal topologies in structural
  design using a homogenization method. Computer Methods in Applied Mechanics
  and Engineering 71(2):197--224. \doi{10.1016/0045-7825(88)90086-2}

\bibitem[{Bourdin(2001)}]{bourdinFiltersTopologyOptimization2001}
Bourdin B (2001) Filters in topology optimization. International Journal for
  Numerical Methods in Engineering 50(9):2143--2158. \doi{10.1002/nme.116}

\bibitem[{Burger(2003)}]{burgerFrameworkConstructionLevel2003}
Burger M (2003) A framework for the construction of level set methods for shape
  optimization and reconstruction. Interfaces and Free Boundaries, Mathematical
  Analysis, Computation and Applications 5(3):301--329. \doi{10.4171/ifb/81}

\bibitem[{Burger et~al.(2004)Burger, Hackl, and
  Ring}]{burgerIncorporatingTopologicalDerivatives2004}
Burger M, Hackl B, Ring W (2004) Incorporating topological derivatives into
  level set methods. Journal of Computational Physics 194(1):344--362.
  \doi{10.1016/j.jcp.2003.09.033}

\bibitem[{Cang et~al.(2019)Cang, Yao, and
  Ren}]{cangOneshotGenerationNearoptimal2019}
Cang R, Yao H, Ren Y (2019) One-shot generation of near-optimal topology
  through theory-driven machine learning. Computer-Aided Design 109:12--21.
  \doi{10.1016/j.cad.2018.12.008}

\bibitem[{Chen et~al.(2025)Chen, Liu, Chai, and
  Shi}]{chenRegularizedLatticeBoltzmann2025}
Chen Y, Liu X, Chai Z, et~al (2025) Regularized lattice {Boltzmann} method
  based maximum principle and energy stability preserving finite-difference
  scheme for the {Allen}-{Cahn} equation. Journal of Computational Physics
  528:113831. \doi{10.1016/j.jcp.2025.113831}

\bibitem[{Dambrine and Kateb(2010)}]{dambrineErsatzMaterialApproximation2010}
Dambrine M, Kateb D (2010) On the ersatz material approximation in level-set
  methods. ESAIM: Control, Optimisation and Calculus of Variations
  16(3):618--634. \doi{10.1051/cocv/2009023}

\bibitem[{De~Gournay(2006)}]{degournayVelocityExtensionLevelset2006}
De~Gournay F (2006) Velocity {Extension} for the {Level}-set {Method} and
  {Multiple} {Eigenvalues} in {Shape} {Optimization}. SIAM Journal on Control
  and Optimization 45(1):343--367. \doi{10.1137/050624108}

\bibitem[{Deetman(2025)}]{deetmanGCMMAMMAPythonPythonImplementation2025}
Deetman A (2025) {GCMMA}-{MMA}-{Python}: {Python} implementation of the
  {Method} of {Moving} {Asymptotes}. \doi{10.5281/zenodo.15459165}

\bibitem[{van Dijk et~al.(2012)van Dijk, Langelaar, and van
  Keulen}]{vandijkExplicitLevelsetbasedTopology2012}
van Dijk NP, Langelaar M, van Keulen F (2012) Explicit level‐set‐based
  topology optimization using an exact {Heaviside} function and consistent
  sensitivity analysis. International Journal for Numerical Methods in
  Engineering 91(1):67--97. \doi{10.1002/nme.4258}

\bibitem[{van Dijk et~al.(2013)van Dijk, Maute, Langelaar, and van
  Keulen}]{vandijkLevelsetMethodsStructural2013}
van Dijk NP, Maute K, Langelaar M, et~al (2013) Level-set methods for
  structural topology optimization: a review. Structural and Multidisciplinary
  Optimization \doi{10.1007/s00158-013-0912-y}

\bibitem[{Fei and Ziyang(2025)}]{feiLevelSetTopology2025}
Fei W, Ziyang Z (2025) Level {Set} {Topology} {Optimization} with {Autonomous}
  {Hole} {Formation} {Using} {Material} {Removal} {Scheme} of {SIMP}. CMES -
  Computer Modeling in Engineering and Sciences 145(2):1689--1710.
  \doi{10.32604/cmes.2025.071256}

\bibitem[{Ferro et~al.(2022)Ferro, Perotto, and
  Gavazzoni}]{ferroNewFluidbasedStrategy2022a}
Ferro N, Perotto S, Gavazzoni M (2022) A new fluid-based strategy for the
  connection of non-matching lattice materials. Structural and
  Multidisciplinary Optimization 65(10):287. \doi{10.1007/s00158-022-03354-2}

\bibitem[{Guest et~al.(2004)Guest, Prévost, and
  Belytschko}]{guestAchievingMinimumLength2004}
Guest JK, Prévost JH, Belytschko T (2004) Achieving minimum length scale in
  topology optimization using nodal design variables and projection functions.
  International Journal for Numerical Methods in Engineering 61(2):238--254.
  \doi{10.1002/nme.1064}

\bibitem[{Ježek et~al.(2025)Ježek, Kopačka, Isoz, Gabriel, Maršálek,
  Šotola, and Halama}]{jezekSmoothGeometryExtraction2025}
Ježek O, Kopačka J, Isoz M, et~al (2025) Smooth geometry extraction from
  {SIMP} topology optimization: {Signed} distance function approach with volume
  preservation. \doi{10.2139/ssrn.5374550}

\bibitem[{Kollmann et~al.(2020)Kollmann, Abueidda, Koric, Guleryuz, and
  Sobh}]{kollmannDeepLearningTopology2020a}
Kollmann HT, Abueidda DW, Koric S, et~al (2020) Deep learning for topology
  optimization of {2D} metamaterials. Materials \& Design 196:109098.
  \doi{10.1016/j.matdes.2020.109098}

\bibitem[{Lazarov and Sigmund(2010)}]{lazarovFiltersTopologyOptimization2010}
Lazarov BS, Sigmund O (2010) Filters in topology optimization based on
  {Helmholtz}‐type differential equations. International Journal for
  Numerical Methods in Engineering \doi{10.1002/nme.3072}

\bibitem[{Liu et~al.(2021)Liu, Yang, Wei, Zhou, and
  Du}]{liuODEdrivenLevelsetDensity2021a}
Liu Y, Yang C, Wei P, et~al (2021) An {ODE}-driven level-set density method for
  topology optimization. Computer Methods in Applied Mechanics and Engineering
  387:114159. \doi{10.1016/j.cma.2021.114159}

\bibitem[{Liu et~al.(2005)Liu, Korvink, and
  Huang}]{liuStructureTopologyOptimization2005}
Liu Z, Korvink J, Huang R (2005) Structure topology optimization: fully coupled
  level set method via {FEMLAB}. Structural and Multidisciplinary Optimization
  29(6):407--417. \doi{10.1007/s00158-004-0503-z}

\bibitem[{Luo et~al.(2007)Luo, Tong, Wang, and
  Wang}]{luoShapeTopologyOptimization2007}
Luo Z, Tong L, Wang MY, et~al (2007) Shape and topology optimization of
  compliant mechanisms using a parameterization level set method. Journal of
  Computational Physics 227(1):680--705. \doi{10.1016/j.jcp.2007.08.011}

\bibitem[{Novotny et~al.(2003)Novotny, Feijóo, Taroco, and
  Padra}]{novotnyTopologicalSensitivityAnalysis2003}
Novotny A, Feijóo R, Taroco E, et~al (2003) Topological sensitivity analysis.
  Computer Methods in Applied Mechanics and Engineering 192:803--829.
  \doi{10.1016/S0045-7825(02)00599-6}

\bibitem[{Noël et~al.(2020)Noël, Schmidt, Messe, Evans, and
  Maute}]{noelAdaptiveLevelSet2020a}
Noël L, Schmidt M, Messe C, et~al (2020) Adaptive level set topology
  optimization using hierarchical {B}-splines. Structural and Multidisciplinary
  Optimization 62(4):1669--1699. \doi{10.1007/s00158-020-02584-6}

\bibitem[{Osher and
  Sethian(1988)}]{osherFrontsPropagatingCurvaturedependent1988}
Osher S, Sethian JA (1988) Fronts propagating with curvature-dependent speed:
  {Algorithms} based on {Hamilton}-{Jacobi} formulations. Journal of
  Computational Physics 79(1):12--49. \doi{10.1016/0021-9991(88)90002-2}

\bibitem[{Otomori et~al.(2015)Otomori, Yamada, Izui, and
  Nishiwaki}]{otomoriMatlabCodeLevel2015}
Otomori M, Yamada T, Izui K, et~al (2015) Matlab code for a level set-based
  topology optimization method using a reaction diffusion equation. Structural
  and Multidisciplinary Optimization 51(5):1159--1172.
  \doi{10.1007/s00158-014-1190-z}

\bibitem[{Sanders et~al.(2021)Sanders, Pereira, and
  Paulino}]{sandersOptimalContinuousMultilattice2021}
Sanders ED, Pereira A, Paulino GH (2021) Optimal and continuous multilattice
  embedding. Science Advances 7(16):eabf4838. \doi{10.1126/sciadv.abf4838}

\bibitem[{Schmidt et~al.(2024)Schmidt, Barrera, Mittal, Swartz, and
  Tortorelli}]{schmidtLevelsetTopologyOptimization2024}
Schmidt MR, Barrera JL, Mittal K, et~al (2024) Level-set topology optimization
  with {PDE} generated conformal meshes. Structural and Multidisciplinary
  Optimization 67(10):184. \doi{10.1007/s00158-024-03870-3}

\bibitem[{Sethian and Wiegmann(2000)}]{sethianStructuralBoundaryDesign2000}
Sethian J, Wiegmann A (2000) Structural {Boundary} {Design} via {Level} {Set}
  and {Immersed} {Interface} {Methods}. Journal of Computational Physics
  163:489--528. \doi{10.1006/jcph.2000.6581}

\bibitem[{Sigmund(2001)}]{sigmund99LineTopology2001}
Sigmund O (2001) A 99 line topology optimization code written in {Matlab}.
  Structural and Multidisciplinary Optimization 21(2):120--127.
  \doi{10.1007/s001580050176}

\bibitem[{Sigmund(2007)}]{sigmundMorphologybasedBlackWhite2007}
Sigmund O (2007) Morphology-based black and white filters for topology
  optimization. Structural and Multidisciplinary Optimization 33(4-5):401--424.
  \doi{10.1007/s00158-006-0087-x}

\bibitem[{Sokolowski and
  Zochowski(2006)}]{sokolowskiTopologicalDerivativeShape2006}
Sokolowski J, Zochowski A (2006) On the {Topological} {Derivative} in {Shape}
  {Optimization}. SIAM Journal on Control and Optimization 37:1251--1272.
  \doi{10.1137/S0363012997323230}

\bibitem[{Svanberg(1987)}]{svanbergMethodMovingAsymptotes1987}
Svanberg K (1987) The method of moving asymptotes—a new method for structural
  optimization. International Journal for Numerical Methods in Engineering
  24(2):359--373. \doi{10.1002/nme.1620240207}

\bibitem[{Tang et~al.(2015)Tang, Kurtz, and
  Zhao}]{tangBidirectionalEvolutionaryStructural2015}
Tang Y, Kurtz A, Zhao YF (2015) Bidirectional {Evolutionary} {Structural}
  {Optimization} ({BESO}) based design method for lattice structure to be
  fabricated by additive manufacturing. Computer-Aided Design 69:91--101.
  \doi{10.1016/j.cad.2015.06.001}

\bibitem[{Wang et~al.(2011)Wang, Lazarov, and
  Sigmund}]{wangProjectionMethodsConvergence2011}
Wang F, Lazarov BS, Sigmund O (2011) On projection methods, convergence and
  robust formulations in topology optimization. Structural and
  Multidisciplinary Optimization 43(6):767--784.
  \doi{10.1007/s00158-010-0602-y}

\bibitem[{Wang and Wang(2006)}]{wangParametricShapeTopology2006}
Wang MY, Wang S (2006) Parametric {Shape} and {Topology} {Optimization} with
  {Radial} {Basis} {Functions}. In: Bendsøe MP, Olhoff N, Sigmund O (eds)
  {IUTAM} {Symposium} on {Topological} {Design} {Optimization} of {Structures},
  {Machines} and {Materials}. Springer Netherlands, Dordrecht, pp 13--22,
  \doi{10.1007/1-4020-4752-5_2}

\bibitem[{Wang et~al.(2003)Wang, Wang, and Guo}]{wangLevelSetMethod2003}
Wang MY, Wang X, Guo D (2003) A level set method for structural topology
  optimization. Computer Methods in Applied Mechanics and Engineering
  192(1):227--246. \doi{10.1016/S0045-7825(02)00559-5}

\bibitem[{Wang et~al.(2025)Wang, Zhu, Zhang, and
  Arai}]{wangIntegratedDesignStructures2025}
Wang R, Zhu B, Zhang X, et~al (2025) Integrated design of structures and
  supports using a hybrid explicit–implicit topology optimization method.
  Computer Methods in Applied Mechanics and Engineering 444:118087.
  \doi{10.1016/j.cma.2025.118087}

\bibitem[{Wang and Wang(2005)}]{wangRadialBasisFunctions2005}
Wang S, Wang MY (2005) Radial basis functions and level set method for
  structural topology optimization. International Journal for Numerical Methods
  in Engineering \doi{10.1002/nme.1536}

\bibitem[{Wang et~al.(2017)Wang, Chen, and
  Wang}]{wangConcurrentDesignConnectable2017}
Wang Y, Chen F, Wang MY (2017) Concurrent design with connectable graded
  microstructures. Computer Methods in Applied Mechanics and Engineering
  317:84--101. \doi{10.1016/j.cma.2016.12.007}

\bibitem[{Wei et~al.(2018)Wei, Li, Li, and Wang}]{wei88lineMATLABCode2018}
Wei P, Li Z, Li X, et~al (2018) An 88-line {MATLAB} code for the parameterized
  level set method based topology optimization using radial basis functions.
  Structural and Multidisciplinary Optimization 58(2):831--849.
  \doi{10.1007/s00158-018-1904-8}

\bibitem[{Wei et~al.(2020)Wei, Wang, Yang, and Wang}]{weiLevelSetBand2020}
Wei P, Wang W, Yang Y, et~al (2020) Level set band method: {A} combination of
  density-based and level set methods for the topology optimization of
  continuums. Frontiers of Mechanical Engineering 15(3):390--405.
  \doi{10.1007/s11465-020-0588-0}

\bibitem[{Yan(2024)}]{yanHybridLevelSet2024}
Yan D (2024) A {Hybrid} {Level} {Set} {Optimization} {Design} {Method} of
  {Functionally} {Graded} {Cellular} {Structures} {Considering} {Connectivity}.
  Computers, Materials and Continua 79(1):1--18. \doi{10.32604/cmc.2024.048870}

\bibitem[{Yang et~al.(2022)Yang, Tian, Shi, and Xia}]{yangLevelSetBased2022}
Yang K, Tian Y, Shi T, et~al (2022) A {Level} {Set} {Based} {Density} {Method}
  for {Optimizing} {Structures} with {Curved} {Grid} {Stiffeners}.
  Computer-Aided Design 153:103407. \doi{10.1016/j.cad.2022.103407}

\bibitem[{Yulin and Xiaoming(2004{\natexlab{a}})}]{yulinLevelSetMethod2004a}
Yulin M, Xiaoming W (2004{\natexlab{a}}) A level set method for structural
  topology optimization and its applications. Advances in Engineering Software
  35:415--441. \doi{10.1016/j.advengsoft.2004.06.004}

\bibitem[{Yulin and Xiaoming(2004{\natexlab{b}})}]{yulinLevelSetMethod2004}
Yulin M, Xiaoming W (2004{\natexlab{b}}) A level set method for structural
  topology optimization with multi-constraints and multi-materials. Acta
  Mechanica Sinica 20(5):507--518. \doi{10.1007/BF02484273}

\bibitem[{Zhang et~al.(2022)Zhang, Li, and
  Gao}]{zhangTopologyOptimizationElastic2022}
Zhang W, Li J, Gao T (2022) Topology optimization of elastic contact problems
  with maximum contact pressure constraint. Structural and Multidisciplinary
  Optimization 65(4):106. \doi{10.1007/s00158-022-03195-z}

\bibitem[{Zhu et~al.(2015)Zhu, Zhang, and
  Fatikow}]{zhuFilterShapeSensitivity2015}
Zhu B, Zhang X, Fatikow S (2015) Filter the shape sensitivity in level
  set-based topology optimization methods. Structural and Multidisciplinary
  Optimization 51(5):1035--1049. \doi{10.1007/s00158-014-1194-8}

\end{thebibliography}
	
\end{document}